\documentclass[reprint,twocolumn,superscriptaddress,preprintnumbers,amsmath,amssymb,aps,prd,floatfix]{revtex4-2}

\usepackage[utf8]{inputenc}
\usepackage{enumerate}
\usepackage{tikz}
\usetikzlibrary{positioning}
\usepackage{comment}
\usepackage{mathtools}
\usepackage{amsfonts}
\usepackage{mathrsfs}
\usepackage{bm}
\usepackage[normalem]{ulem}
\usepackage{bbold}
\usepackage{braket}
\usepackage{slashed}
\usepackage{dsfont}
\usepackage{float}
\usepackage{dcolumn}% Align table columns on decimal point
\usepackage{amssymb,amsmath}
\usepackage{titlesec}

\usepackage{graphicx}
\usepackage{color}
\usepackage{array}

\usepackage{placeins}
\usepackage{booktabs}
\usepackage{xspace}
\usepackage{hyperref}
\usepackage[nameinlink]{cleveref}
\usepackage{bookmark}
\usepackage{units}

\def\Eq#1{Eq.~\labelcref{#1}}
\def\Eqs#1{Eqs.~\labelcref{#1}}

\def\Fig#1{Fig.~\labelcref{#1}}

\def\sec#1{Sec.~\labelcref{#1}}

\setkeys{Gin}{width=0.48\textwidth}

\usepackage{booktabs}
\usepackage{multirow}

\newcolumntype{C}{>{$}c<{$}}
\AtBeginDocument{
	\heavyrulewidth=.08em
	\lightrulewidth=.05em
	\cmidrulewidth=.03em
	\belowrulesep=.65ex
	\belowbottomsep=0pt
	\aboverulesep=.4ex
	\abovetopsep=0pt
	\cmidrulesep=\doublerulesep
	\cmidrulekern=.5em
	\defaultaddspace=.5em
}

\graphicspath{{./figures/}}
\usepackage{xifthen}
\usepackage{xcolor}

\newcommand{\gettitle}{Probing moat regime via baryon number correlations}

\newcommand{\getDalianAffiliation}{\affiliation{School of Physics, Dalian University of Technology, Dalian, 116024, P.R. China}}

\newcommand{\getGiessenAffiliation}{\affiliation{Institut f\"ur Theoretische Physik, Justus-Liebig-Universit\"at Gie\ss en, 35392 Gie\ss en, Germany}}

\newcommand{\getCCNUAffiliation}{\affiliation{Key Laboratory of Quark \& Lepton Physics (MOE) and Institute of Particle Physics, Central China Normal University, Wuhan 430079, China}}

\newcommand{\avg}[1]{\left\langle #1 \right\rangle}

\hypersetup{
	colorlinks,
	linkcolor={blue!75!black},
	citecolor={blue!75!black},
	urlcolor={blue!75!black}, 
	pdftitle={\gettitle},
	pdfauthor={},
	pdfkeywords={}
	{} 
	bookmarksopen=true,
	bookmarksopenlevel=2,
	bookmarksnumbered=true
}

\begin{document}
\title{\gettitle}

\author{Jing Wu}
\getDalianAffiliation

\author{Sheng-nan Han}
\getDalianAffiliation

\author{Shi Yin}
\getGiessenAffiliation

\author{Xiaofeng Luo}
\email{xfluo@ccnu.edu.cn}
\getCCNUAffiliation

\author{Wei-jie Fu}
\email{wjfu@dlut.edu.cn}
\getDalianAffiliation

\begin{abstract}

We propose the momentum-dependent baryon number correlation as a probe of the moat phase, a phase of spatial modulation characterized by a non-monotonic momentum dependence of collective excitations. Baryon number correlations and fluctuations, encoding the off-shell dynamics of the sigma mode, are sensitive not only to the dynamics of the critical end point (CEP) in the QCD phase diagram, but also to the moat behavior. We find that the moat behavior significantly slows the decay of the baryon number correlation with increasing momentum. We also discuss the relation between the femtoscopic correlation function and the baryon number correlation, which offers a way to measure the latter in heavy-ion collisions.

\end{abstract}

\maketitle

%%%%%%%%%%%%%%%%%%%%%%%%%%%%%%%%%%%%%%%%%%%%%%%%%%%%%%%%%%%
%%%%%%%%%%%%%%%%%%%%%%%%%%%%%%%%%%%%%%%%%%%%%%%%%%%%%%%%%%%
\emph{Introduction.--} 
Driven by progress in heavy-ion experiments and facilities worldwide dedicated to high baryon density, e.g., the Beam Energy Scan (BES) experiment at RHIC \cite{STAR:2020tga, STAR:2021fge, STAR:2022vlo, STAR:2022etb, STAR:2025zdq, Luo:2017faz}, HIRFL/CEE and HIAF/H-NS in China \cite{Yang:2013yeb}, FAIR/CBM in Germany  \cite{Friman:2011zz}, and NICA/MPD in Russia \cite{Sorin:2011zz}, high-baryon-density physics, in particular the QCD phase diagram at high baryon chemical potential, has become a cutting-edge frontier at the interface of nuclear physics, high-energy physics and nuclear astrophysics.

A prominent feature of the QCD phase diagram at high baryon density is the possible existence of a critical end point (CEP), where the continuous chiral crossover meets the first-order phase transition as the baryon chemical potential increases \cite{Stephanov:2007fk, Bzdak:2019pkr, Fu:2022gou, Fukushima:2025ujk, Fischer:2026uni}. Although the existence and location of the CEP remain an open question, recent years have seen significant progress in both experimental searches and theoretical predictions for the CEP. The STAR collaboration has reported that the kurtosis of net-proton number fluctuations, which is sensitive to critical fluctuations of the CEP, deviates from non-critical-point model calculations with sizable significance \cite{STAR:2025zdq}. On the theoretical side, various theoretical approaches, including functional QCD within the functional renormalization group (fRG) \cite{Fu:2019hdw, Braun:2023qak, Fu:2024rto, Pawlowski:2025jpg, Fu:2026qnl, Wang:2026xwa} or Dyson-Schwinger equation (DSE) \cite{Gao:2020fbl, Gunkel:2021oya, Lu:2025cls, Lu:2026ezr}, lattice QCD based on the large chemical extrapolation of Yang-Lee edge singularities \cite{Basar:2023nkp, Clarke:2024ugt, Adam:2025phc} or contours of constant entropy density \cite{Shah:2024img, Borsanyi:2025dyp}, have converged on a consistent picture: if a CEP exists on the QCD phase diagram, it is likely located in a region of relatively large baryon chemical potential, with $\mu_B/T \gtrsim 4 \sim 5$, where $\mu_B$ and $T$ stand for the baryon chemical potential and temperature, respectively.

\begin{figure}[t]
\includegraphics[width=0.45\textwidth]{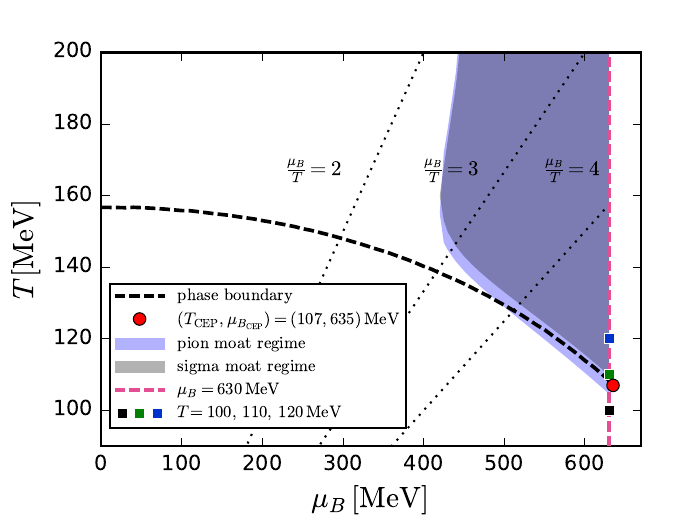}
\caption{QCD phase diagram obtained from the fRG approach to QCD at finite temperature and densities \cite{Fu:2019hdw, Fu:2024rto}. The blue and gray regions correspond to the moat regimes extracted from the pion and sigma correlation functions, respectively.}\label{fig:phasediagram-moat}
\end{figure}

In addition to the CEP, other novel phases may exist in the high-baryon-density region, among which the moat phase has attracted considerable attention in recent years. The moat phase is also referred to as the moat regime. With increasing baryon chemical potential, QCD matter, like normal matter, tends to develop spatial modulation, e.g., an inhomogeneous state. In the moat phase a fully inhomogeneous state is still out of reach; nevertheless, some features of spatial modulation already begin to emerge. For example, the collective excitation mode of quark matter carrying the quantum numbers of scalar or pseudoscalar mesons develops a nontrivial momentum dependence, such that the minimum of its dispersion relation lies at a finite rather than vanishing momentum. The moat phase was first identified in a computation of the QCD phase diagram within the fRG approach \cite{Fu:2019hdw}, cf. \Fig{fig:phasediagram-moat}, where the wave function of the scalar and pseudoscalar mesons at vanishing momentum was found to be negative in a region of the phase diagram at relatively large baryon chemical potential. Subsequently, signatures of the moat phase in meson transverse momentum spectra and two-particle correlation functions were investigated \cite{Pisarski:2021qof}. The pion Hanbury-Brown--Twiss (HBT) interferometry in the moat phase was also investigated \cite{Rennecke:2023xhc}. A dilepton signal from pions in the moat phase was proposed in \cite{Nussinov:2024erh}; see, e.g., \cite{Rennecke:2025kub, Cao:2025zvh, Pawlowski:2025jpg, Rennecke:2026ziy} for recent discussions of the moat phase.

The mechanism underlying the moat phase was recently studied in \cite{Fu:2024rto}, where the moat behavior was shown to arise from the Landau damping of quarks near the Fermi surface. Consequently, the moat behavior is only carried by mesonic collective modes in the spacelike region. Therefore, observables sensitive to off-shell, in particular spacelike, mesons could be used to search for the moat phase in heavy-ion experiments. This motivates the present Letter. We propose using the momentum-dependent baryon number correlations to search for the moat phase. We find that the baryon number correlation is sensitive to the off-shell sigma propagator, and hence to the sigma moat.

In this Letter we first discuss the general formalism for calculating the two-point baryon number correlations, which receive contributions from a one-particle-irreducible diagram and a one-particle-reducible diagram. The latter contains an off-shell sigma propagator. The baryon number correlations are then computed within the fRG approach to QCD across the phase diagram. We find that in the moat phase the decay of baryon number correlation with momentum is significantly suppressed in comparison to the case in the normal phase. The supplement presents the derivation of correlation functions for a general operator, the relation between baryon number correlations and femtoscopic correlation functions, the conserved current and the resulting properties of two-point baryon number correlations, and explicit expressions for the flow equations.

%
%%%%%%%%%%%%%%%%%%%%%%%%%%%%%
%%%%%%%%%%%%%%%%%%%%%%%%%%%%%
%

%%%%%%%%%%%%%%%%%%%%%%%%%%%%%%%%%%%%%%%%%%%%%%%%%%%%%%%%%%%
%%%%%%%%%%%%%%%%%%%%%%%%%%%%%%%%%%%%%%%%%%%%%%%%%%%%%%%%%%%
\emph{Two-point baryon number correlations.--} 
We begin with the two-point baryon number correlation function in imaginary time, i.e., in the Euclidean formalism:
\begin{align}
    C_2^B(\tau_1-\tau_2,\bm{x}_1-\bm{x}_2)\equiv \Big \langle \mathcal{T} \Big(\delta n_B(\tau_1,\bm{x}_1) \,\delta n_B(\tau_2,\bm{x}_2)\Big)\Big \rangle\,,\label{eq:C2B}
\end{align}
where $\mathcal{T}$ denotes time ordering and $\langle\cdots \rangle$ denotes an ensemble average. The baryon number fluctuation operator in \Eq{eq:C2B} reads
\begin{align}
    \delta n_B(\tau,\bm{x})= n_B(\tau,\bm{x})-\langle n_B(\tau,\bm{x})\rangle\,,
\end{align}
with the baryon number density
\begin{align}
    n_B(\tau,\bm{x})=\frac{1}{3} \,\bar q(\tau,\bm{x}) \gamma_0 q(\tau,\bm{x}) \,,\label{eq:nB}
\end{align}
where $q(\tau,\bm{x})$ is the quark field; in this work we consider the two-flavor $u$ and $d$ light quarks with $q=(q_u, q_d)$. The Fourier transform of the two-point baryon number correlation function in \Eq{eq:C2B} is given by
\begin{align}
    C_2^B(p_0,\bm{p})\equiv \int_{0}^{1/T} d{\tau}\int d^3\bm{x}\, C_2^B(\tau,\bm{x}) e^{-\mathrm{i}(p_0 \tau+\bm{p}\cdot\bm{x})}\,,\label{}
\end{align}
with the temperature $T$ and the Matsubara frequency $p_0=2\pi nT~(n\in\mathbb{Z})$.

Because of their relevance to experiment, equal-time correlation functions are of particular importance. For example, baryon number fluctuations---among the most important observables in the search for the CEP in heavy-ion collisions---can be related to equal-time correlation functions. The second-order baryon number cumulant, i.e., the variance of the baryon number distribution, reads
\begin{align}
    \langle(\delta N_B)^2 \rangle=\Big \langle \mathcal{T}\Big(\delta N_B(\tau_1)\delta N_B(\tau_2)\Big) \Big\rangle \bigg\vert_{\tau_1=\tau_2}\,, \label{eq:deltaNB2}
\end{align}
where the net-baryon number
\begin{align}
    N_B(\tau)=\int d^3\bm{x}\, n_B(\tau,\bm{x})\,.
\end{align}
As shown explicitly in the supplement, cf. \Eq{eq:deltaNB2-C2B}, the cumulant can be expressed in terms of the correlation function as
\begin{align}
    \langle(\delta N_B)^2 \rangle =V C_2^B(\tau=0,\bm{p}=0)\,,
\end{align}
with
\begin{align}
    C_2^B(\tau=0,\bm{p}=0)= T\sum_n C_2^B(p_0,\bm{p}=0)\,,
\end{align}
where $V$ denotes the volume. Thus, the second-order baryon number fluctuation is nothing but the equal-time baryon number correlation with vanishing momentum. The generalized baryon number susceptibility commonly used in the literature reads
\begin{align}
    \chi^B_2= \frac{1}{VT^3}\langle(\delta N_B)^2 \rangle=\frac{1}{T^3} C_2^B(\tau=0,\bm{p}=0)\,,
\end{align}
for the second-order fluctuations. Moreover, as shown in the supplement, conservation of the baryon number current implies the general property
\begin{align}
    C_2^B(p_0=0,\bm{p}=0)=\sum_{n=-\infty}^{\infty} C_2^B(p_0,\bm{p}=0)\,,
\end{align}
which is independent of the computational method and can therefore serve to verify the validity of the approximations employed.

The discussion above shows that the equal-time baryon number correlation at vanishing momentum provides a global measure of baryon number fluctuations in the QCD matter produced in heavy-ion collisions. Extending it to finite momenta would allow one to probe the spatial structure of the fluctuations, thereby revealing further properties of QCD matter. The relation between the equal-time correlation at finite momentum and the femtoscopic correlation function is discussed in detail in the supplement, providing an approach to measure the momentum-dependent baryon number correlation in heavy-ion experiments with femtoscopic techniques.

%
%%%%%%%%%%%%%%%%%%%%%%%%%%%%%
\begin{figure}[t]
\includegraphics[width=0.45\textwidth]{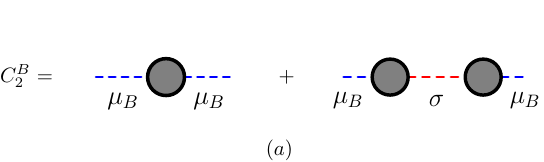}
\includegraphics[width=0.45\textwidth]{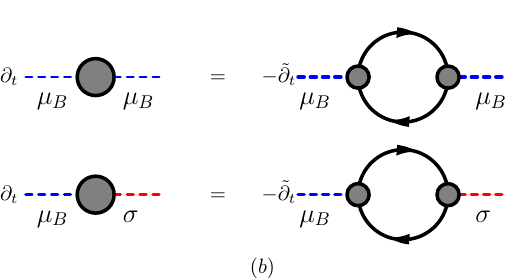}
\caption{(a): Decomposition of the two-point baryon number correlation into a one-particle-irreducible (1PI) diagram and a one-particle-reducible (1PR) diagram. In the 1PR diagram, two 1PI parts are connected by a sigma propagator.\\
 (b): Diagrammatic representation of the flow equations for the 1PI correlation functions $\Gamma^{(2)}_{\mu_B \mu_B}$ and $\Gamma^{(2)}_{\mu_B \sigma}$, where the solid lines and blobs stand for the quark propagators and the corresponding vertices. The RG time is given by $t=\ln(k/\Lambda)$, where $k$ and $\Lambda$ denote the RG scale and a reference scale, respectively. $\tilde \partial_t$ indicates that the derivative acts only on the regulator in the propagators.}\label{fig:C2-diagram}
\end{figure}
%%%%%%%%%%%%%%%%%%%%%%%%%%%%%
%

%
%%%%%%%%%%%%%%%%%%%%%%%%%%%%%
\begin{figure*}[t]
\includegraphics[width=0.33\textwidth]{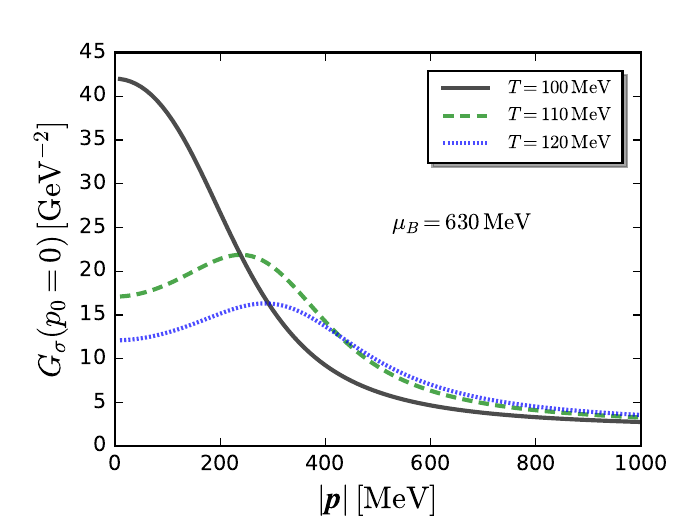}%\hspace{0.1cm}
\includegraphics[width=0.33\textwidth]{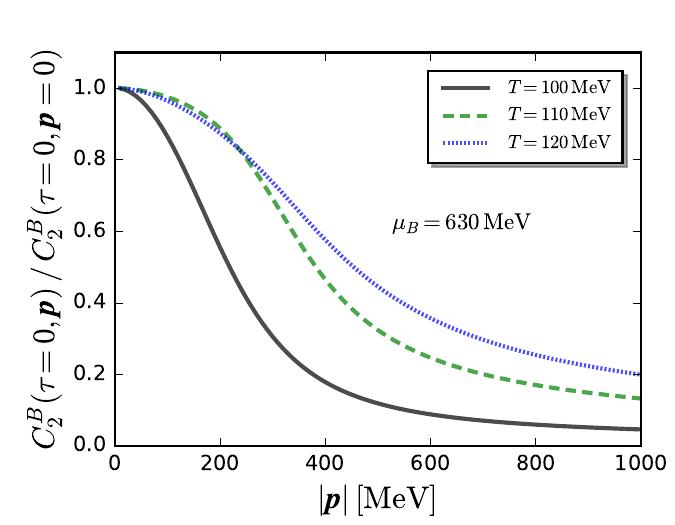}%\hspace{0.1cm}
\includegraphics[width=0.33\textwidth]{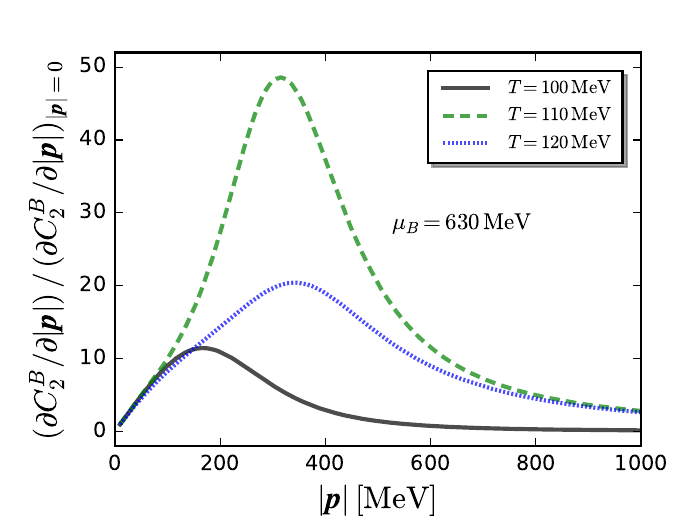}
\caption{Spatial momentum dependence of the sigma propagator (left), the baryon number correlation (middle) and its derivative with respect to momentum at $\mu_B=630$ MeV for three temperatures.}
\label{fig:Gsig-C2B}
\end{figure*}
%%%%%%%%%%%%%%%%%%%%%%%%%%%%%
%

%
%%%%%%%%%%%%%%%%%%%%%%%%%%%%%
\begin{figure}[t]
\includegraphics[width=0.45\textwidth]{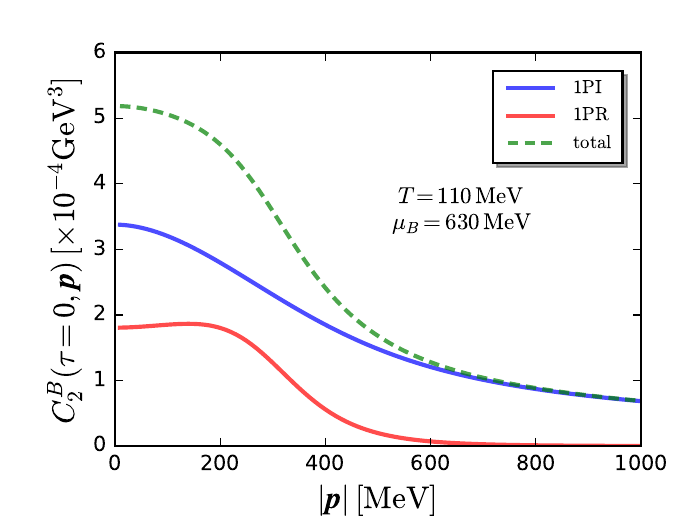}
\caption{Baryon number correlation as a function of spatial momentum in the moat regime with $T=110$ MeV and $\mu_B=630$ MeV. The individual contributions from the 1PI and 1PR diagrams in panel (a) of \Fig{fig:C2-diagram} are shown explicitly.}\label{fig:C2_components}
\end{figure}
%%%%%%%%%%%%%%%%%%%%%%%%%%%%%
%

In order to compute the baryon number correlation functions in \Eq{eq:C2B}, we introduce a field $\mu_B(x)$ conjugate to the baryon number density $n_B(x)$ with $x=(\tau,\bm{x})$. This is simply a generalization of the baryon chemical potential to a spacetime-dependent field. In fact, the discussion can be extended to a generic operator $O(x)$, with conjugate source $\mu_O(x)$. The correlation function for $O(x)$ is derived in detail in the supplement; for the baryon number it reads
\begin{align}
    C_2^B &=-\frac{\delta^2 \Gamma}{\delta \mu_B \delta \mu_B} +\frac{\delta^2 \Gamma}{\delta \mu_B \delta \Phi_a}\bigg(\frac{\delta^2 \Gamma}{\delta \Phi \delta \Phi}\bigg)^{-1}_{ab}\frac{\delta^2 \Gamma}{\delta \Phi_b \delta \mu_B}\,,\label{eq:C2B-expr}
\end{align}
where $\Gamma$ denotes the one-particle-irreducible (1PI) effective action, and $\Phi$ stands for all the fields involved in the theory. \Eq{eq:C2B-expr} shows clearly that the two-point correlation receives contributions from two parts: one is a 1PI diagram, the other a one-particle-reducible (1PR) diagram in which two 1PI vertices are connected by a propagator, as shown in panel (a) of \Fig{fig:C2-diagram}. Note that \Eq{eq:C2B-expr} was also obtained in our previous paper \cite{Han:2025sld}.

In the functional renormalization group (fRG) approach to QCD, cf., \cite{Fu:2019hdw, Fu:2024rto}, one has $\Phi_a\,(a=A, c, \bar{c}, q, \bar{q}, \phi)$, corresponding to the gluon, ghost, anti-ghost, quark, anti-quark, and composite meson fields,  respectively. In this Letter, we consider the scalar and pseudoscalar mesonic degrees of freedom for the two-flavor light quarks, i.e., $\phi_i=(\sigma,\bm{\pi})$, which are the most relevant for the QCD chiral phase transition and critical fluctuations related to the CEP on the phase diagram. Since the baryon number density in \Eq{eq:nB} is a bosonic operator, the vertex $\delta^2 \Gamma/(\delta \mu_B \delta \Phi_a)$ in \Eq{eq:C2B-expr} is non-vanishing only when $\Phi_a$ is bosonic as well. Moreover, due to the finite gluon mass gap in the vacuum \cite{Fu:2025hcm} as well as the Debye screening mass at finite temperature \cite{Fu:2019hdw}, gluon dynamics is relevant mainly at energy scales well above those of the chiral phase transition, with the renormalization group (RG) scale, e.g., $k \gtrsim 1$ GeV. Consequently, the 1PR diagram of the gluon propagator in panel (a) of \Fig{fig:C2-diagram} can be safely ignored, leaving only 1PR diagrams in which meson propagators connect the two 1PI parts. On the other hand, the vertex $\delta^2 \Gamma/(\delta \mu_B \delta \pi)$ vanishes by parity conservation. Thus the pion propagator does not contribute to the baryon correlation, and only the scalar sigma propagator does. Therefore, \Eq{eq:C2B-expr} reduces to
\begin{align}
    C_2^B &=-\frac{\delta^2 \Gamma}{\delta \mu_B \delta \mu_B} +\frac{\delta^2 \Gamma}{\delta \mu_B \delta \sigma}G_\sigma\frac{\delta^2 \Gamma}{\delta \sigma \delta \mu_B}\,,\label{eq:C2B-expr-sigma}
\end{align}
whose diagrammatic representation is given in panel (a) of \Fig{fig:C2-diagram}. Here the sigma propagator reads
\begin{align}
    G_\sigma &=\left(\Gamma^{(2)}_{\sigma \sigma}\right)^{-1}=\left(\frac{\delta^2 \Gamma}{\delta \sigma \delta \sigma}\right)^{-1}\,,\label{}
\end{align}
with the two-point correlation function of the sigma mode in momentum space
\begin{align}
    \Gamma^{(2)}_{\sigma \sigma}(p)&=Z_{\sigma}^{\parallel}(p_0, \bm{p})\,p_0^2+Z_{\sigma}^{\perp}(p_0, \bm{p})\,\bm{p}^2+m^2_{\sigma}\,,\label{eq:Gam2sig2}
\end{align}
where $Z_{\sigma}^{\parallel}$ and $Z_{\sigma}^{\perp}$ stand for the longitudinal and transverse wave functions, respectively, and $m_{\sigma}$ is the bare mass of the sigma mode. Note that the sigma propagator in \Eq{eq:C2B-expr-sigma} is off-shell, and therefore it carries information about the medium properties, such as the moat mode of collective excitations in the regime of high baryon chemical potential, which is directly reflected by the fact that $Z_{\sigma}^{\perp}$ is negative at small momentum; see, e.g., \cite{Fu:2019hdw, Fu:2024rto} for more details.

%%%%%%%%%%%%%%%%%%%%%%%%%%%%%%%%%%%%%%%%%%%%%%%%%%%%%%%%%%%
%%%%%%%%%%%%%%%%%%%%%%%%%%%%%%%%%%%%%%%%%%%%%%%%%%%%%%%%%%%
\emph{Correlation functions computed from QCD.--} 
\Cref{eq:C2B-expr-sigma} shows that the calculation of baryon number correlation $C_2^B$ reduces to the computation of three 1PI correlation functions $\Gamma^{(2)}_{\mu_B \mu_B} \equiv \delta^2 \Gamma/(\delta \mu_B \delta \mu_B)$, $\Gamma^{(2)}_{\mu_B \sigma} \equiv \delta^2 \Gamma/(\delta \mu_B \delta \sigma)$, and $\Gamma^{(2)}_{\sigma \sigma}$. In this Letter, we compute them within the fRG approach to first-principles QCD at finite temperature and density \cite{Fu:2019hdw, Fu:2024rto}. The mesonic correlation function, e.g., $\Gamma^{(2)}_{\sigma \sigma}$, has been discussed in detail in \cite{Fu:2024rto}, and we employ the relevant results therein. The other correlation functions $\Gamma^{(2)}_{\mu_B \mu_B}$ and $\Gamma^{(2)}_{\mu_B \sigma}$ can be calculated from their respective flow equations, which are shown in panel (b) of \Fig{fig:C2-diagram}. Their explicit expressions are presented in the supplement.

%%%%%%%%%%%%%%%%%%%%%%%%%%%%%%%%%%%%%%%%%%%%%%%%%%%%%%%%%%%
%%%%%%%%%%%%%%%%%%%%%%%%%%%%%%%%%%%%%%%%%%%%%%%%%%%%%%%%%%%
\emph{Results and discussions.--}
In \Fig{fig:phasediagram-moat} we show the QCD phase diagram obtained within the fRG approach to QCD at finite temperature and density \cite{Fu:2019hdw, Fu:2024rto}. The phase boundary for the chiral crossover is indicated by the black dashed line, and the CEP is marked by the red circle with $(T_{_\text{CEP}},\mu_{B_{\text{CEP}}})=(107, 635)$ MeV. The blue and gray areas indicate the pion and sigma moat regimes, respectively. A vertical magenta dashed line at $\mu_B=630$ MeV is also depicted on the phase diagram. We choose three representative points on this line, marked by the black, green, and blue squares, which correspond to $T=100,\, 110,\, 120$ MeV, respectively. The black square lies outside the sigma moat regime, whereas the other two lie inside it. In what follows, we would like to investigate the two-point baryon number correlations on the three representative points, in order to extract the effects of moat behavior on the baryon number correlations.

The sigma propagator at the three representative points in \Fig{fig:phasediagram-moat} is shown in the left panel of \Fig{fig:Gsig-C2B}, where the zeroth mode of Matsubara frequency is adopted. In the moat phase with $T=110,\, 120$ MeV, the sigma propagator develops a pronounced peak at a finite momentum, $|\bm{p}|\sim 200-400$ MeV, in contrast to the case of $T=100$ MeV, where the sigma propagator decays monotonously with spatial momentum. This is consistent with the characteristic moat behavior of correlation functions.

We proceed to investigate the equal-time baryon number correlation $C_2^B(\tau=0, \bm{p})$ and its interplay with the moat regime. In the middle panel of \Fig{fig:Gsig-C2B}, we show the momentum dependence of baryon number correlations at the three representative points. For ease of comparison, the baryon number correlations are normalized to their values at $\bm{p}=0$. As seen by comparing the green and blue curves with the black one, the finite-momentum peak in the sigma propagator slows the decay of the equal-time baryon number correlation with momentum and induces a slight upward bump.

This is more clearly shown in \Fig{fig:C2_components}, where the individual contributions from the two diagrams in panel (a) of \Fig{fig:C2-diagram} are depicted. The 1PI diagram always decreases monotonically with momentum, whereas the 1PR diagram develops a modest bump at around $|\bm{p}|\sim 200$ MeV, arising directly from the peak structure of the off-shell sigma propagator in the 1PR diagram, as shown in panel (a) of \Fig{fig:C2-diagram}. Although the bump structure on the red curve in \Fig{fig:C2_components} is partly masked in the sum of the two diagrams, as shown by the green curve in \Fig{fig:C2_components}, the resulting total correlation still differs markedly from the case without the moat behavior. Comparing the green and blue curves with the black one in the middle panel of \Fig{fig:Gsig-C2B}, one finds that the baryon number correlation as a function of momentum in the moat regime is broader than that in the normal phase. In the right panel of \Fig{fig:Gsig-C2B}, we depict the derivative of the baryon number correlation with respect to momentum, again normalized to their values at vanishing momentum. It is found in the moat phase the correlation derivative exhibits a pronounced peak around $|\bm{p}|\sim 200-400$ MeV, while the peak in the normal phase is less prominent and located at $|\bm{p}|< 200$ MeV.

%%%%%%%%%%%%%%%%%%%%%%%%%%%%%%%%%%%%%%%%%%%%%%%%%%%%%%%%%%%%%%%%%%%%%%%%%%%%%%%%%%%%%%%%%%%%%%%%%%%%%%%%%%%%%%%%%%%%%%%
\emph{Conclusions.--}
In this Letter, we have studied the signatures of the moat phase in the baryon number correlations. Baryon number fluctuations and correlations not only are sensitive to critical fluctuations associated with the CEP, but also carry the behavior of moat phase. Both have a common origin: the off-shell dynamics of the sigma mode is encoded in baryon number fluctuations and correlations. The properties of QCD matter are well captured by the off-shell sigma mode: near the CEP, the correlation length, being inversely proportional to the sigma mass, increases significantly; in the moat phase, the sigma propagator develops a peak structure at a finite momentum rather than at vanishing momentum.

The baryon number correlations are computed within the fRG approach to QCD across the phase diagram. We compare the momentum dependence of the baryon number correlation in the moat and normal phases. It is found that the moat behavior significantly suppresses the decay of the baryon number correlation with increasing momentum. The baryon number correlation as a function of momentum in the moat phase is remarkably broader than that in the normal phase.

We also propose using femtoscopy to measure the baryon number correlation in heavy-ion experiments. We have derived the relation between the baryon number correlation and the femtoscopic correlation function. We find that the baryon number correlation modifies the emission source, an effect that is encoded in the femtoscopic correlation function.

%%%%%%%%%%%%%%%%%%%%%%%%%%%%
\emph{Acknowledgements.--}
We thank Fei Gao, Jan M. Pawlowski, Fabian Rennecke, and Nu Xu for discussions and comments. We also thank the members of the fQCD collaboration \cite{fQCD} for collaboration on related projects.
We are indebted to ChatGPT for assisting us in deriving the relation between the baryon number correlation and the femtoscopic correlation function presented the relevant section in the supplement.
W.J. Fu and X.F. Luo are supported by the National Natural Science Foundation of China under Contract No.\ 12447102. 
X.F. Luo is also supported by the National Natural Science Foundation of China under Contract No.\ 12525509, and the National Key Research and Development Program of China under Contract No.\ 2022YFA1604900, and the Fundamental Research Funds for the Central Universities (XJ2026000302).

\bibliography{ref-lib}% Produces the bibliography via BibTeX.

\begin{thebibliography}{38}%
\makeatletter
\providecommand \@ifxundefined [1]{%
 \@ifx{#1\undefined}
}%
\providecommand \@ifnum [1]{%
 \ifnum #1\expandafter \@firstoftwo
 \else \expandafter \@secondoftwo
 \fi
}%
\providecommand \@ifx [1]{%
 \ifx #1\expandafter \@firstoftwo
 \else \expandafter \@secondoftwo
 \fi
}%
\providecommand \natexlab [1]{#1}%
\providecommand \enquote  [1]{``#1''}%
\providecommand \bibnamefont  [1]{#1}%
\providecommand \bibfnamefont [1]{#1}%
\providecommand \citenamefont [1]{#1}%
\providecommand \href@noop [0]{\@secondoftwo}%
\providecommand \href [0]{\begingroup \@sanitize@url \@href}%
\providecommand \@href[1]{\@@startlink{#1}\@@href}%
\providecommand \@@href[1]{\endgroup#1\@@endlink}%
\providecommand \@sanitize@url [0]{\catcode `\\12\catcode `\$12\catcode
  `\&12\catcode `\#12\catcode `\^12\catcode `\_12\catcode `\%12\relax}%
\providecommand \@@startlink[1]{}%
\providecommand \@@endlink[0]{}%
\providecommand \url  [0]{\begingroup\@sanitize@url \@url }%
\providecommand \@url [1]{\endgroup\@href {#1}{\urlprefix }}%
\providecommand \urlprefix  [0]{URL }%
\providecommand \Eprint [0]{\href }%
\providecommand \doibase [0]{https://doi.org/}%
\providecommand \selectlanguage [0]{\@gobble}%
\providecommand \bibinfo  [0]{\@secondoftwo}%
\providecommand \bibfield  [0]{\@secondoftwo}%
\providecommand \translation [1]{[#1]}%
\providecommand \BibitemOpen [0]{}%
\providecommand \bibitemStop [0]{}%
\providecommand \bibitemNoStop [0]{.\EOS\space}%
\providecommand \EOS [0]{\spacefactor3000\relax}%
\providecommand \BibitemShut  [1]{\csname bibitem#1\endcsname}%
\let\auto@bib@innerbib\@empty
%</preamble>
\bibitem [{\citenamefont {Adam}\ \emph {et~al.}(2021)\citenamefont {Adam} \emph
  {et~al.}}]{STAR:2020tga}%
  \BibitemOpen
  \bibfield  {author} {\bibinfo {author} {\bibfnamefont {J.}~\bibnamefont
  {Adam}} \emph {et~al.} (\bibinfo {collaboration} {STAR}),\ }\bibfield
  {title} {\bibinfo {title} {{Nonmonotonic Energy Dependence of Net-Proton
  Number Fluctuations}},\ }\href
  {https://doi.org/10.1103/PhysRevLett.126.092301} {\bibfield  {journal}
  {\bibinfo  {journal} {Phys. Rev. Lett.}\ }\textbf {\bibinfo {volume} {126}},\
  \bibinfo {pages} {092301} (\bibinfo {year} {2021})},\ \Eprint
  {https://arxiv.org/abs/2001.02852} {arXiv:2001.02852 [nucl-ex]} \BibitemShut
  {NoStop}%
\bibitem [{\citenamefont {Abdallah}\ \emph {et~al.}(2022)\citenamefont
  {Abdallah} \emph {et~al.}}]{STAR:2021fge}%
  \BibitemOpen
  \bibfield  {author} {\bibinfo {author} {\bibfnamefont {M.~S.}\ \bibnamefont
  {Abdallah}} \emph {et~al.} (\bibinfo {collaboration} {STAR}),\ }\bibfield
  {title} {\bibinfo {title} {{Measurements of Proton High Order Cumulants in
  $\sqrt{s_{_{\mathrm{NN}}}}$ = 3 GeV Au+Au Collisions and Implications for the
  QCD Critical Point}},\ }\href
  {https://doi.org/10.1103/PhysRevLett.128.202303} {\bibfield  {journal}
  {\bibinfo  {journal} {Phys. Rev. Lett.}\ }\textbf {\bibinfo {volume} {128}},\
  \bibinfo {pages} {202303} (\bibinfo {year} {2022})},\ \Eprint
  {https://arxiv.org/abs/2112.00240} {arXiv:2112.00240 [nucl-ex]} \BibitemShut
  {NoStop}%
\bibitem [{\citenamefont {Aboona}\ \emph {et~al.}(2023)\citenamefont {Aboona}
  \emph {et~al.}}]{STAR:2022vlo}%
  \BibitemOpen
  \bibfield  {author} {\bibinfo {author} {\bibfnamefont {B.}~\bibnamefont
  {Aboona}} \emph {et~al.} (\bibinfo {collaboration} {STAR}),\ }\bibfield
  {title} {\bibinfo {title} {{Beam Energy Dependence of Fifth and Sixth-Order
  Net-proton Number Fluctuations in Au+Au Collisions at RHIC}},\ }\href
  {https://doi.org/10.1103/PhysRevLett.130.082301} {\bibfield  {journal}
  {\bibinfo  {journal} {Phys. Rev. Lett.}\ }\textbf {\bibinfo {volume} {130}},\
  \bibinfo {pages} {082301} (\bibinfo {year} {2023})},\ \Eprint
  {https://arxiv.org/abs/2207.09837} {arXiv:2207.09837 [nucl-ex]} \BibitemShut
  {NoStop}%
\bibitem [{\citenamefont {Abdallah}\ \emph {et~al.}(2023)\citenamefont
  {Abdallah} \emph {et~al.}}]{STAR:2022etb}%
  \BibitemOpen
  \bibfield  {author} {\bibinfo {author} {\bibfnamefont {M.}~\bibnamefont
  {Abdallah}} \emph {et~al.} (\bibinfo {collaboration} {STAR}),\ }\bibfield
  {title} {\bibinfo {title} {{Higher-order cumulants and correlation functions
  of proton multiplicity distributions in sNN=3~GeV~Au+Au collisions at the
  RHIC STAR experiment}},\ }\href {https://doi.org/10.1103/PhysRevC.107.024908}
  {\bibfield  {journal} {\bibinfo  {journal} {Phys. Rev. C}\ }\textbf {\bibinfo
  {volume} {107}},\ \bibinfo {pages} {024908} (\bibinfo {year} {2023})},\
  \Eprint {https://arxiv.org/abs/2209.11940} {arXiv:2209.11940 [nucl-ex]}
  \BibitemShut {NoStop}%
\bibitem [{\citenamefont {Aboona}\ \emph {et~al.}(2025)\citenamefont {Aboona}
  \emph {et~al.}}]{STAR:2025zdq}%
  \BibitemOpen
  \bibfield  {author} {\bibinfo {author} {\bibfnamefont {B.~E.}\ \bibnamefont
  {Aboona}} \emph {et~al.} (\bibinfo {collaboration} {STAR}),\ }\bibfield
  {title} {\bibinfo {title} {{Precision Measurement of Net-Proton-Number
  Fluctuations in Au+Au Collisions at RHIC}},\ }\href
  {https://doi.org/10.1103/9l69-2d7p} {\bibfield  {journal} {\bibinfo
  {journal} {Phys. Rev. Lett.}\ }\textbf {\bibinfo {volume} {135}},\ \bibinfo
  {pages} {142301} (\bibinfo {year} {2025})},\ \Eprint
  {https://arxiv.org/abs/2504.00817} {arXiv:2504.00817 [nucl-ex]} \BibitemShut
  {NoStop}%
\bibitem [{\citenamefont {Luo}\ and\ \citenamefont {Xu}(2017)}]{Luo:2017faz}%
  \BibitemOpen
  \bibfield  {author} {\bibinfo {author} {\bibfnamefont {X.}~\bibnamefont
  {Luo}}\ and\ \bibinfo {author} {\bibfnamefont {N.}~\bibnamefont {Xu}},\
  }\bibfield  {title} {\bibinfo {title} {{Search for the QCD Critical Point
  with Fluctuations of Conserved Quantities in Relativistic Heavy-Ion
  Collisions at RHIC : An Overview}},\ }\href
  {https://doi.org/10.1007/s41365-017-0257-0} {\bibfield  {journal} {\bibinfo
  {journal} {Nucl. Sci. Tech.}\ }\textbf {\bibinfo {volume} {28}},\ \bibinfo
  {pages} {112} (\bibinfo {year} {2017})},\ \Eprint
  {https://arxiv.org/abs/1701.02105} {arXiv:1701.02105 [nucl-ex]} \BibitemShut
  {NoStop}%
%%CITATION = ARXIV:1701.02105;%%
\bibitem [{\citenamefont {Yang}\ \emph {et~al.}(2013)\citenamefont {Yang} \emph
  {et~al.}}]{Yang:2013yeb}%
  \BibitemOpen
  \bibfield  {author} {\bibinfo {author} {\bibfnamefont {J.~C.}\ \bibnamefont
  {Yang}} \emph {et~al.},\ }\bibfield  {title} {\bibinfo {title} {{High
  Intensity heavy ion Accelerator Facility (HIAF) in China}},\ }\bibfield
  {booktitle} {\emph {\bibinfo {booktitle} {{Proceedings, 16th International
  Conference on Electromagnetic Isotope Separators and Techniques Related to
  their Applications (EMIS 2012): Matsue, Japan, December 2-7, 2012}}},\ }\href
  {https://doi.org/10.1016/j.nimb.2013.08.046} {\bibfield  {journal} {\bibinfo
  {journal} {Nucl. Instrum. Meth.}\ }\textbf {\bibinfo {volume} {B317}},\
  \bibinfo {pages} {263} (\bibinfo {year} {2013})}\BibitemShut {NoStop}%
%%CITATION = NUIMA,B317,263;%%
\bibitem [{\citenamefont {Friman}\ \emph {et~al.}(2011)\citenamefont {Friman},
  \citenamefont {Hohne}, \citenamefont {Knoll}, \citenamefont {Leupold},
  \citenamefont {Randrup}, \citenamefont {Rapp},\ and\ \citenamefont
  {Senger}}]{Friman:2011zz}%
  \BibitemOpen
  \bibfield  {author} {\bibinfo {author} {\bibfnamefont {B.}~\bibnamefont
  {Friman}}, \bibinfo {author} {\bibfnamefont {C.}~\bibnamefont {Hohne}},
  \bibinfo {author} {\bibfnamefont {J.}~\bibnamefont {Knoll}}, \bibinfo
  {author} {\bibfnamefont {S.}~\bibnamefont {Leupold}}, \bibinfo {author}
  {\bibfnamefont {J.}~\bibnamefont {Randrup}}, \bibinfo {author} {\bibfnamefont
  {R.}~\bibnamefont {Rapp}},\ and\ \bibinfo {author} {\bibfnamefont
  {P.}~\bibnamefont {Senger}},\ }\bibfield  {title} {\bibinfo {title} {{The CBM
  physics book: Compressed baryonic matter in laboratory experiments}},\ }\href
  {https://doi.org/10.1007/978-3-642-13293-3} {\bibfield  {journal} {\bibinfo
  {journal} {Lect. Notes Phys.}\ }\textbf {\bibinfo {volume} {814}},\ \bibinfo
  {pages} {pp.1} (\bibinfo {year} {2011})}\BibitemShut {NoStop}%
%%CITATION = LNPHA,814,pp.1;%%
\bibitem [{\citenamefont {Sorin}\ \emph {et~al.}(2011)\citenamefont {Sorin},
  \citenamefont {Kekelidze}, \citenamefont {Kovalenko}, \citenamefont
  {Lednicky}, \citenamefont {Meshkov},\ and\ \citenamefont
  {Trubnikov}}]{Sorin:2011zz}%
  \BibitemOpen
  \bibfield  {author} {\bibinfo {author} {\bibfnamefont {A.}~\bibnamefont
  {Sorin}}, \bibinfo {author} {\bibfnamefont {V.}~\bibnamefont {Kekelidze}},
  \bibinfo {author} {\bibfnamefont {A.}~\bibnamefont {Kovalenko}}, \bibinfo
  {author} {\bibfnamefont {R.}~\bibnamefont {Lednicky}}, \bibinfo {author}
  {\bibfnamefont {I.}~\bibnamefont {Meshkov}},\ and\ \bibinfo {author}
  {\bibfnamefont {G.}~\bibnamefont {Trubnikov}},\ }\bibfield  {title} {\bibinfo
  {title} {{Heavy-ion program at NICA/MPD at JINR}},\ }\bibfield  {booktitle}
  {\emph {\bibinfo {booktitle} {{Proceedings, 4th International Conference on
  Hard and Electromagnetic Probes of High-Energy Nuclear Collisions (Hard
  Probes 2010): Eilat, Israel, October 10-15, 2010}}},\ }\href
  {https://doi.org/10.1016/j.nuclphysa.2011.02.118} {\bibfield  {journal}
  {\bibinfo  {journal} {Nucl. Phys.}\ }\textbf {\bibinfo {volume} {A855}},\
  \bibinfo {pages} {510} (\bibinfo {year} {2011})}\BibitemShut {NoStop}%
%%CITATION = NUPHA,A855,510;%%
\bibitem [{\citenamefont {Stephanov}(2006)}]{Stephanov:2007fk}%
  \BibitemOpen
  \bibfield  {author} {\bibinfo {author} {\bibfnamefont {M.~A.}\ \bibnamefont
  {Stephanov}},\ }\bibfield  {title} {\bibinfo {title} {{QCD phase diagram: An
  Overview}},\ }\bibfield  {booktitle} {\emph {\bibinfo {booktitle}
  {{Proceedings, 24th International Symposium on Lattice Field Theory (Lattice
  2006): Tucson, USA, July 23-28, 2006}}},\ }\href@noop {} {\bibfield
  {journal} {\bibinfo  {journal} {PoS}\ }\textbf {\bibinfo {volume}
  {LAT2006}},\ \bibinfo {pages} {024} (\bibinfo {year} {2006})},\ \Eprint
  {https://arxiv.org/abs/hep-lat/0701002} {arXiv:hep-lat/0701002 [hep-lat]}
  \BibitemShut {NoStop}%
%%CITATION = HEP-LAT/0701002;%%
\bibitem [{\citenamefont {Bzdak}\ \emph {et~al.}(2020)\citenamefont {Bzdak},
  \citenamefont {Esumi}, \citenamefont {Koch}, \citenamefont {Liao},
  \citenamefont {Stephanov},\ and\ \citenamefont {Xu}}]{Bzdak:2019pkr}%
  \BibitemOpen
  \bibfield  {author} {\bibinfo {author} {\bibfnamefont {A.}~\bibnamefont
  {Bzdak}}, \bibinfo {author} {\bibfnamefont {S.}~\bibnamefont {Esumi}},
  \bibinfo {author} {\bibfnamefont {V.}~\bibnamefont {Koch}}, \bibinfo {author}
  {\bibfnamefont {J.}~\bibnamefont {Liao}}, \bibinfo {author} {\bibfnamefont
  {M.}~\bibnamefont {Stephanov}},\ and\ \bibinfo {author} {\bibfnamefont
  {N.}~\bibnamefont {Xu}},\ }\bibfield  {title} {\bibinfo {title} {{Mapping the
  Phases of Quantum Chromodynamics with Beam Energy Scan}},\ }\href
  {https://doi.org/10.1016/j.physrep.2020.01.005} {\bibfield  {journal}
  {\bibinfo  {journal} {Phys. Rept.}\ }\textbf {\bibinfo {volume} {853}},\
  \bibinfo {pages} {1} (\bibinfo {year} {2020})},\ \Eprint
  {https://arxiv.org/abs/1906.00936} {arXiv:1906.00936 [nucl-th]} \BibitemShut
  {NoStop}%
\bibitem [{\citenamefont {Fu}(2022)}]{Fu:2022gou}%
  \BibitemOpen
  \bibfield  {author} {\bibinfo {author} {\bibfnamefont {W.-j.}\ \bibnamefont
  {Fu}},\ }\bibfield  {title} {\bibinfo {title} {{QCD at finite temperature and
  density within the fRG approach: an overview}},\ }\href
  {https://doi.org/10.1088/1572-9494/ac86be} {\bibfield  {journal} {\bibinfo
  {journal} {Commun. Theor. Phys.}\ }\textbf {\bibinfo {volume} {74}},\
  \bibinfo {pages} {097304} (\bibinfo {year} {2022})},\ \Eprint
  {https://arxiv.org/abs/2205.00468} {arXiv:2205.00468 [hep-ph]} \BibitemShut
  {NoStop}%
\bibitem [{\citenamefont {Fukushima}(2025)}]{Fukushima:2025ujk}%
  \BibitemOpen
  \bibfield  {author} {\bibinfo {author} {\bibfnamefont {K.}~\bibnamefont
  {Fukushima}},\ }\bibfield  {title} {\bibinfo {title} {{QCD phase diagram and
  astrophysical implications}},\ }\href
  {https://doi.org/10.1016/j.jspc.2025.100066} {\bibfield  {journal} {\bibinfo
  {journal} {J. Subatomic Part. Cosmol.}\ }\textbf {\bibinfo {volume} {3}},\
  \bibinfo {pages} {100066} (\bibinfo {year} {2025})},\ \Eprint
  {https://arxiv.org/abs/2501.01907} {arXiv:2501.01907 [hep-ph]} \BibitemShut
  {NoStop}%
\bibitem [{\citenamefont {Fischer}\ and\ \citenamefont
  {Pawlowski}(2026)}]{Fischer:2026uni}%
  \BibitemOpen
  \bibfield  {author} {\bibinfo {author} {\bibfnamefont {C.~S.}\ \bibnamefont
  {Fischer}}\ and\ \bibinfo {author} {\bibfnamefont {J.~M.}\ \bibnamefont
  {Pawlowski}},\ }\bibfield  {title} {\bibinfo {title} {{Phase structure and
  observables at high densities from first principles QCD}},\ }\href@noop {} {\
   (\bibinfo {year} {2026})},\ \Eprint {https://arxiv.org/abs/2603.11135}
  {arXiv:2603.11135 [hep-ph]} \BibitemShut {NoStop}%
\bibitem [{\citenamefont {Fu}\ \emph {et~al.}(2020)\citenamefont {Fu},
  \citenamefont {Pawlowski},\ and\ \citenamefont {Rennecke}}]{Fu:2019hdw}%
  \BibitemOpen
  \bibfield  {author} {\bibinfo {author} {\bibfnamefont {W.-j.}\ \bibnamefont
  {Fu}}, \bibinfo {author} {\bibfnamefont {J.~M.}\ \bibnamefont {Pawlowski}},\
  and\ \bibinfo {author} {\bibfnamefont {F.}~\bibnamefont {Rennecke}},\
  }\bibfield  {title} {\bibinfo {title} {{QCD phase structure at finite
  temperature and density}},\ }\href
  {https://doi.org/10.1103/PhysRevD.101.054032} {\bibfield  {journal} {\bibinfo
   {journal} {Phys. Rev. D}\ }\textbf {\bibinfo {volume} {101}},\ \bibinfo
  {pages} {054032} (\bibinfo {year} {2020})},\ \Eprint
  {https://arxiv.org/abs/1909.02991} {arXiv:1909.02991 [hep-ph]} \BibitemShut
  {NoStop}%
\bibitem [{\citenamefont {Braun}\ \emph {et~al.}(2023)\citenamefont {Braun}
  \emph {et~al.}}]{Braun:2023qak}%
  \BibitemOpen
  \bibfield  {author} {\bibinfo {author} {\bibfnamefont {J.}~\bibnamefont
  {Braun}} \emph {et~al.},\ }\bibfield  {title} {\bibinfo {title} {{Soft modes
  in hot QCD matter}},\ }\href@noop {} {\  (\bibinfo {year} {2023})},\ \Eprint
  {https://arxiv.org/abs/2310.19853} {arXiv:2310.19853 [hep-ph]} \BibitemShut
  {NoStop}%
\bibitem [{\citenamefont {Fu}\ \emph {et~al.}(2025{\natexlab{a}})\citenamefont
  {Fu}, \citenamefont {Pawlowski}, \citenamefont {Pisarski}, \citenamefont
  {Rennecke}, \citenamefont {Wen},\ and\ \citenamefont {Yin}}]{Fu:2024rto}%
  \BibitemOpen
  \bibfield  {author} {\bibinfo {author} {\bibfnamefont {W.-j.}\ \bibnamefont
  {Fu}}, \bibinfo {author} {\bibfnamefont {J.~M.}\ \bibnamefont {Pawlowski}},
  \bibinfo {author} {\bibfnamefont {R.~D.}\ \bibnamefont {Pisarski}}, \bibinfo
  {author} {\bibfnamefont {F.}~\bibnamefont {Rennecke}}, \bibinfo {author}
  {\bibfnamefont {R.}~\bibnamefont {Wen}},\ and\ \bibinfo {author}
  {\bibfnamefont {S.}~\bibnamefont {Yin}},\ }\bibfield  {title} {\bibinfo
  {title} {{QCD moat regime and its real-time properties}},\ }\href
  {https://doi.org/10.1103/PhysRevD.111.094026} {\bibfield  {journal} {\bibinfo
   {journal} {Phys. Rev. D}\ }\textbf {\bibinfo {volume} {111}},\ \bibinfo
  {pages} {094026} (\bibinfo {year} {2025}{\natexlab{a}})},\ \Eprint
  {https://arxiv.org/abs/2412.15949} {arXiv:2412.15949 [hep-ph]} \BibitemShut
  {NoStop}%
\bibitem [{\citenamefont {Pawlowski}\ \emph {et~al.}(2025)\citenamefont
  {Pawlowski}, \citenamefont {Rennecke},\ and\ \citenamefont
  {Sattler}}]{Pawlowski:2025jpg}%
  \BibitemOpen
  \bibfield  {author} {\bibinfo {author} {\bibfnamefont {J.~M.}\ \bibnamefont
  {Pawlowski}}, \bibinfo {author} {\bibfnamefont {F.}~\bibnamefont
  {Rennecke}},\ and\ \bibinfo {author} {\bibfnamefont {F.~R.}\ \bibnamefont
  {Sattler}},\ }\bibfield  {title} {\bibinfo {title} {{Inhomogeneous
  instabilities in high-density QCD}},\ }\href@noop {} {\  (\bibinfo {year}
  {2025})},\ \Eprint {https://arxiv.org/abs/2512.20510} {arXiv:2512.20510
  [hep-ph]} \BibitemShut {NoStop}%
\bibitem [{\citenamefont {Fu}\ \emph {et~al.}(2026)\citenamefont {Fu},
  \citenamefont {Huang}, \citenamefont {Pawlowski}, \citenamefont {Rennecke},
  \citenamefont {Wen},\ and\ \citenamefont {Yin}}]{Fu:2026qnl}%
  \BibitemOpen
  \bibfield  {author} {\bibinfo {author} {\bibfnamefont {W.-j.}\ \bibnamefont
  {Fu}}, \bibinfo {author} {\bibfnamefont {C.}~\bibnamefont {Huang}}, \bibinfo
  {author} {\bibfnamefont {J.~M.}\ \bibnamefont {Pawlowski}}, \bibinfo {author}
  {\bibfnamefont {F.}~\bibnamefont {Rennecke}}, \bibinfo {author}
  {\bibfnamefont {R.}~\bibnamefont {Wen}},\ and\ \bibinfo {author}
  {\bibfnamefont {S.}~\bibnamefont {Yin}},\ }\bibfield  {title} {\bibinfo
  {title} {{Strangeness neutrality and the QCD phase diagram}},\ }\href@noop {}
  {\  (\bibinfo {year} {2026})},\ \Eprint {https://arxiv.org/abs/2603.13455}
  {arXiv:2603.13455 [hep-ph]} \BibitemShut {NoStop}%
\bibitem [{\citenamefont {Wang}\ \emph {et~al.}(2026)\citenamefont {Wang},
  \citenamefont {Zhou}, \citenamefont {Huang}, \citenamefont {Wen},
  \citenamefont {Yin},\ and\ \citenamefont {Fu}}]{Wang:2026xwa}%
  \BibitemOpen
  \bibfield  {author} {\bibinfo {author} {\bibfnamefont {Z.-n.}\ \bibnamefont
  {Wang}}, \bibinfo {author} {\bibfnamefont {L.-j.}\ \bibnamefont {Zhou}},
  \bibinfo {author} {\bibfnamefont {C.}~\bibnamefont {Huang}}, \bibinfo
  {author} {\bibfnamefont {R.}~\bibnamefont {Wen}}, \bibinfo {author}
  {\bibfnamefont {S.}~\bibnamefont {Yin}},\ and\ \bibinfo {author}
  {\bibfnamefont {W.-j.}\ \bibnamefont {Fu}},\ }\bibfield  {title} {\bibinfo
  {title} {{Fierz-complete four-quark interactions and the QCD phase
  diagram}},\ }\href {https://doi.org/10.1103/ymgd-32dj} {\bibfield  {journal}
  {\bibinfo  {journal} {Phys. Rev. D}\ }\textbf {\bibinfo {volume} {114}},\
  \bibinfo {pages} {094028} (\bibinfo {year} {2026})},\ \Eprint
  {https://arxiv.org/abs/2607.07354} {arXiv:2607.07354 [hep-ph]} \BibitemShut
  {NoStop}%
\bibitem [{\citenamefont {Gao}\ and\ \citenamefont
  {Pawlowski}(2021)}]{Gao:2020fbl}%
  \BibitemOpen
  \bibfield  {author} {\bibinfo {author} {\bibfnamefont {F.}~\bibnamefont
  {Gao}}\ and\ \bibinfo {author} {\bibfnamefont {J.~M.}\ \bibnamefont
  {Pawlowski}},\ }\bibfield  {title} {\bibinfo {title} {{Chiral phase structure
  and critical end point in QCD}},\ }\href
  {https://doi.org/10.1016/j.physletb.2021.136584} {\bibfield  {journal}
  {\bibinfo  {journal} {Phys. Lett. B}\ }\textbf {\bibinfo {volume} {820}},\
  \bibinfo {pages} {136584} (\bibinfo {year} {2021})},\ \Eprint
  {https://arxiv.org/abs/2010.13705} {arXiv:2010.13705 [hep-ph]} \BibitemShut
  {NoStop}%
\bibitem [{\citenamefont {Gunkel}\ and\ \citenamefont
  {Fischer}(2021)}]{Gunkel:2021oya}%
  \BibitemOpen
  \bibfield  {author} {\bibinfo {author} {\bibfnamefont {P.~J.}\ \bibnamefont
  {Gunkel}}\ and\ \bibinfo {author} {\bibfnamefont {C.~S.}\ \bibnamefont
  {Fischer}},\ }\bibfield  {title} {\bibinfo {title} {{Locating the critical
  endpoint of QCD: Mesonic backcoupling effects}},\ }\href
  {https://doi.org/10.1103/PhysRevD.104.054022} {\bibfield  {journal} {\bibinfo
   {journal} {Phys. Rev. D}\ }\textbf {\bibinfo {volume} {104}},\ \bibinfo
  {pages} {054022} (\bibinfo {year} {2021})},\ \Eprint
  {https://arxiv.org/abs/2106.08356} {arXiv:2106.08356 [hep-ph]} \BibitemShut
  {NoStop}%
\bibitem [{\citenamefont {Lu}\ \emph {et~al.}(2026{\natexlab{a}})\citenamefont
  {Lu}, \citenamefont {Gao}, \citenamefont {Liu},\ and\ \citenamefont
  {Pawlowski}}]{Lu:2025cls}%
  \BibitemOpen
  \bibfield  {author} {\bibinfo {author} {\bibfnamefont {Y.}~\bibnamefont
  {Lu}}, \bibinfo {author} {\bibfnamefont {F.}~\bibnamefont {Gao}}, \bibinfo
  {author} {\bibfnamefont {Y.-x.}\ \bibnamefont {Liu}},\ and\ \bibinfo {author}
  {\bibfnamefont {J.~M.}\ \bibnamefont {Pawlowski}},\ }\bibfield  {title}
  {\bibinfo {title} {{Finite density signatures of confining and chiral
  dynamics in QCD thermodynamics and fluctuations of conserved charges}},\
  }\href {https://doi.org/10.1103/s1kg-cl9p} {\bibfield  {journal} {\bibinfo
  {journal} {Phys. Rev. D}\ }\textbf {\bibinfo {volume} {113}},\ \bibinfo
  {pages} {054019} (\bibinfo {year} {2026}{\natexlab{a}})},\ \Eprint
  {https://arxiv.org/abs/2504.05099} {arXiv:2504.05099 [hep-ph]} \BibitemShut
  {NoStop}%
\bibitem [{\citenamefont {Lu}\ \emph {et~al.}(2026{\natexlab{b}})\citenamefont
  {Lu}, \citenamefont {Fischer}, \citenamefont {Gao}, \citenamefont {Liu},\
  and\ \citenamefont {Pawlowski}}]{Lu:2026ezr}%
  \BibitemOpen
  \bibfield  {author} {\bibinfo {author} {\bibfnamefont {Y.}~\bibnamefont
  {Lu}}, \bibinfo {author} {\bibfnamefont {C.~S.}\ \bibnamefont {Fischer}},
  \bibinfo {author} {\bibfnamefont {F.}~\bibnamefont {Gao}}, \bibinfo {author}
  {\bibfnamefont {Y.-x.}\ \bibnamefont {Liu}},\ and\ \bibinfo {author}
  {\bibfnamefont {J.~M.}\ \bibnamefont {Pawlowski}},\ }\bibfield  {title}
  {\bibinfo {title} {{Extracting freeze-out conditions in beam energy scan via
  functional QCD}},\ }\href@noop {} {\  (\bibinfo {year}
  {2026}{\natexlab{b}})},\ \Eprint {https://arxiv.org/abs/2603.09336}
  {arXiv:2603.09336 [hep-ph]} \BibitemShut {NoStop}%
\bibitem [{\citenamefont {Basar}(2024)}]{Basar:2023nkp}%
  \BibitemOpen
  \bibfield  {author} {\bibinfo {author} {\bibfnamefont {G.}~\bibnamefont
  {Basar}},\ }\bibfield  {title} {\bibinfo {title} {{QCD critical point,
  Lee-Yang edge singularities, and Pad{\'e} resummations}},\ }\href
  {https://doi.org/10.1103/PhysRevC.110.015203} {\bibfield  {journal} {\bibinfo
   {journal} {Phys. Rev. C}\ }\textbf {\bibinfo {volume} {110}},\ \bibinfo
  {pages} {015203} (\bibinfo {year} {2024})},\ \Eprint
  {https://arxiv.org/abs/2312.06952} {arXiv:2312.06952 [hep-th]} \BibitemShut
  {NoStop}%
\bibitem [{\citenamefont {Clarke}\ \emph {et~al.}(2025)\citenamefont {Clarke},
  \citenamefont {Dimopoulos}, \citenamefont {Di~Renzo}, \citenamefont
  {Goswami}, \citenamefont {Schmidt}, \citenamefont {Singh},\ and\
  \citenamefont {Zambello}}]{Clarke:2024ugt}%
  \BibitemOpen
  \bibfield  {author} {\bibinfo {author} {\bibfnamefont {D.~A.}\ \bibnamefont
  {Clarke}}, \bibinfo {author} {\bibfnamefont {P.}~\bibnamefont {Dimopoulos}},
  \bibinfo {author} {\bibfnamefont {F.}~\bibnamefont {Di~Renzo}}, \bibinfo
  {author} {\bibfnamefont {J.}~\bibnamefont {Goswami}}, \bibinfo {author}
  {\bibfnamefont {C.}~\bibnamefont {Schmidt}}, \bibinfo {author} {\bibfnamefont
  {S.}~\bibnamefont {Singh}},\ and\ \bibinfo {author} {\bibfnamefont
  {K.}~\bibnamefont {Zambello}},\ }\bibfield  {title} {\bibinfo {title}
  {{Searching for the QCD critical end point using multipoint Pad{\'e}
  approximations}},\ }\href {https://doi.org/10.1103/y6kg-ry8x} {\bibfield
  {journal} {\bibinfo  {journal} {Phys. Rev. D}\ }\textbf {\bibinfo {volume}
  {112}},\ \bibinfo {pages} {L091504} (\bibinfo {year} {2025})},\ \Eprint
  {https://arxiv.org/abs/2405.10196} {arXiv:2405.10196 [hep-lat]} \BibitemShut
  {NoStop}%
\bibitem [{\citenamefont {Adam}\ \emph {et~al.}(2026)\citenamefont {Adam},
  \citenamefont {Bors{\'a}nyi}, \citenamefont {Fodor}, \citenamefont
  {Guenther}, \citenamefont {Kumar}, \citenamefont {Parotto}, \citenamefont
  {P{\'a}sztor},\ and\ \citenamefont {Wong}}]{Adam:2025phc}%
  \BibitemOpen
  \bibfield  {author} {\bibinfo {author} {\bibfnamefont {A.}~\bibnamefont
  {Adam}}, \bibinfo {author} {\bibfnamefont {S.}~\bibnamefont {Bors{\'a}nyi}},
  \bibinfo {author} {\bibfnamefont {Z.}~\bibnamefont {Fodor}}, \bibinfo
  {author} {\bibfnamefont {J.~N.}\ \bibnamefont {Guenther}}, \bibinfo {author}
  {\bibfnamefont {P.}~\bibnamefont {Kumar}}, \bibinfo {author} {\bibfnamefont
  {P.}~\bibnamefont {Parotto}}, \bibinfo {author} {\bibfnamefont
  {A.}~\bibnamefont {P{\'a}sztor}},\ and\ \bibinfo {author} {\bibfnamefont
  {C.~H.}\ \bibnamefont {Wong}},\ }\bibfield  {title} {\bibinfo {title}
  {{High-precision baryon number cumulants from lattice QCD in a finite box:
  Cumulant ratios, Lee-Yang zeros, and critical endpoint predictions}},\ }\href
  {https://doi.org/10.1103/pcjv-74sj} {\bibfield  {journal} {\bibinfo
  {journal} {Phys. Rev. D}\ }\textbf {\bibinfo {volume} {113}},\ \bibinfo
  {pages} {074525} (\bibinfo {year} {2026})},\ \Eprint
  {https://arxiv.org/abs/2507.13254} {arXiv:2507.13254 [hep-lat]} \BibitemShut
  {NoStop}%
\bibitem [{\citenamefont {Shah}\ \emph {et~al.}(2026)\citenamefont {Shah},
  \citenamefont {Hippert}, \citenamefont {Noronha}, \citenamefont {Ratti},\
  and\ \citenamefont {Vovchenko}}]{Shah:2024img}%
  \BibitemOpen
  \bibfield  {author} {\bibinfo {author} {\bibfnamefont {H.}~\bibnamefont
  {Shah}}, \bibinfo {author} {\bibfnamefont {M.}~\bibnamefont {Hippert}},
  \bibinfo {author} {\bibfnamefont {J.}~\bibnamefont {Noronha}}, \bibinfo
  {author} {\bibfnamefont {C.}~\bibnamefont {Ratti}},\ and\ \bibinfo {author}
  {\bibfnamefont {V.}~\bibnamefont {Vovchenko}},\ }\bibfield  {title} {\bibinfo
  {title} {{Locating the QCD critical point through contours of constant
  entropy density}},\ }\href {https://doi.org/10.1103/cbwj-4jfl} {\bibfield
  {journal} {\bibinfo  {journal} {Phys. Rev. C}\ }\textbf {\bibinfo {volume}
  {113}},\ \bibinfo {pages} {L012201} (\bibinfo {year} {2026})},\ \Eprint
  {https://arxiv.org/abs/2410.16206} {arXiv:2410.16206 [hep-ph]} \BibitemShut
  {NoStop}%
\bibitem [{\citenamefont {Borsanyi}\ \emph {et~al.}(2025)\citenamefont
  {Borsanyi}, \citenamefont {Fodor}, \citenamefont {Guenther}, \citenamefont
  {Parotto}, \citenamefont {Pasztor}, \citenamefont {Ratti}, \citenamefont
  {Vovchenko},\ and\ \citenamefont {Wong}}]{Borsanyi:2025dyp}%
  \BibitemOpen
  \bibfield  {author} {\bibinfo {author} {\bibfnamefont {S.}~\bibnamefont
  {Borsanyi}}, \bibinfo {author} {\bibfnamefont {Z.}~\bibnamefont {Fodor}},
  \bibinfo {author} {\bibfnamefont {J.~N.}\ \bibnamefont {Guenther}}, \bibinfo
  {author} {\bibfnamefont {P.}~\bibnamefont {Parotto}}, \bibinfo {author}
  {\bibfnamefont {A.}~\bibnamefont {Pasztor}}, \bibinfo {author} {\bibfnamefont
  {C.}~\bibnamefont {Ratti}}, \bibinfo {author} {\bibfnamefont
  {V.}~\bibnamefont {Vovchenko}},\ and\ \bibinfo {author} {\bibfnamefont
  {C.~H.}\ \bibnamefont {Wong}},\ }\bibfield  {title} {\bibinfo {title}
  {{Lattice QCD constraints on the critical point from an improved precision
  equation of state}},\ }\href {https://doi.org/10.1103/rj6r-dmg9} {\bibfield
  {journal} {\bibinfo  {journal} {Phys. Rev. D}\ }\textbf {\bibinfo {volume}
  {112}},\ \bibinfo {pages} {L111505} (\bibinfo {year} {2025})},\ \Eprint
  {https://arxiv.org/abs/2502.10267} {arXiv:2502.10267 [hep-lat]} \BibitemShut
  {NoStop}%
\bibitem [{\citenamefont {Pisarski}\ and\ \citenamefont
  {Rennecke}(2021)}]{Pisarski:2021qof}%
  \BibitemOpen
  \bibfield  {author} {\bibinfo {author} {\bibfnamefont {R.~D.}\ \bibnamefont
  {Pisarski}}\ and\ \bibinfo {author} {\bibfnamefont {F.}~\bibnamefont
  {Rennecke}},\ }\bibfield  {title} {\bibinfo {title} {{Signatures of Moat
  Regimes in Heavy-Ion Collisions}},\ }\href
  {https://doi.org/10.1103/PhysRevLett.127.152302} {\bibfield  {journal}
  {\bibinfo  {journal} {Phys. Rev. Lett.}\ }\textbf {\bibinfo {volume} {127}},\
  \bibinfo {pages} {152302} (\bibinfo {year} {2021})},\ \Eprint
  {https://arxiv.org/abs/2103.06890} {arXiv:2103.06890 [hep-ph]} \BibitemShut
  {NoStop}%
\bibitem [{\citenamefont {Rennecke}\ \emph {et~al.}(2023)\citenamefont
  {Rennecke}, \citenamefont {Pisarski},\ and\ \citenamefont
  {Rischke}}]{Rennecke:2023xhc}%
  \BibitemOpen
  \bibfield  {author} {\bibinfo {author} {\bibfnamefont {F.}~\bibnamefont
  {Rennecke}}, \bibinfo {author} {\bibfnamefont {R.~D.}\ \bibnamefont
  {Pisarski}},\ and\ \bibinfo {author} {\bibfnamefont {D.~H.}\ \bibnamefont
  {Rischke}},\ }\bibfield  {title} {\bibinfo {title} {{Particle interferometry
  in a moat regime}},\ }\href {https://doi.org/10.1103/PhysRevD.107.116011}
  {\bibfield  {journal} {\bibinfo  {journal} {Phys. Rev. D}\ }\textbf {\bibinfo
  {volume} {107}},\ \bibinfo {pages} {116011} (\bibinfo {year} {2023})},\
  \Eprint {https://arxiv.org/abs/2301.11484} {arXiv:2301.11484 [hep-ph]}
  \BibitemShut {NoStop}%
\bibitem [{\citenamefont {Nussinov}\ \emph {et~al.}(2025)\citenamefont
  {Nussinov}, \citenamefont {Ogilvie}, \citenamefont {Pannullo}, \citenamefont
  {Pisarski}, \citenamefont {Rennecke}, \citenamefont {Schindler},\ and\
  \citenamefont {Winstel}}]{Nussinov:2024erh}%
  \BibitemOpen
  \bibfield  {author} {\bibinfo {author} {\bibfnamefont {Z.}~\bibnamefont
  {Nussinov}}, \bibinfo {author} {\bibfnamefont {M.~C.}\ \bibnamefont
  {Ogilvie}}, \bibinfo {author} {\bibfnamefont {L.}~\bibnamefont {Pannullo}},
  \bibinfo {author} {\bibfnamefont {R.~D.}\ \bibnamefont {Pisarski}}, \bibinfo
  {author} {\bibfnamefont {F.}~\bibnamefont {Rennecke}}, \bibinfo {author}
  {\bibfnamefont {S.~T.}\ \bibnamefont {Schindler}},\ and\ \bibinfo {author}
  {\bibfnamefont {M.}~\bibnamefont {Winstel}},\ }\bibfield  {title} {\bibinfo
  {title} {{Dilepton Production from Moaton Quasiparticles}},\ }\href
  {https://doi.org/10.1103/1f8w-p4m4} {\bibfield  {journal} {\bibinfo
  {journal} {Phys. Rev. Lett.}\ }\textbf {\bibinfo {volume} {135}},\ \bibinfo
  {pages} {101904} (\bibinfo {year} {2025})},\ \Eprint
  {https://arxiv.org/abs/2410.22418} {arXiv:2410.22418 [hep-ph]} \BibitemShut
  {NoStop}%
\bibitem [{\citenamefont {Rennecke}\ and\ \citenamefont
  {Yin}(2026{\natexlab{a}})}]{Rennecke:2025kub}%
  \BibitemOpen
  \bibfield  {author} {\bibinfo {author} {\bibfnamefont {F.}~\bibnamefont
  {Rennecke}}\ and\ \bibinfo {author} {\bibfnamefont {S.}~\bibnamefont {Yin}},\
  }\bibfield  {title} {\bibinfo {title} {{Dissecting the moat regime at low
  energies: Renormalization and the phase structure}},\ }\href
  {https://doi.org/10.1103/kms3-qz9r} {\bibfield  {journal} {\bibinfo
  {journal} {Phys. Rev. D}\ }\textbf {\bibinfo {volume} {113}},\ \bibinfo
  {pages} {074015} (\bibinfo {year} {2026}{\natexlab{a}})},\ \Eprint
  {https://arxiv.org/abs/2510.06712} {arXiv:2510.06712 [hep-ph]} \BibitemShut
  {NoStop}%
\bibitem [{\citenamefont {Cao}(2025)}]{Cao:2025zvh}%
  \BibitemOpen
  \bibfield  {author} {\bibinfo {author} {\bibfnamefont {G.}~\bibnamefont
  {Cao}},\ }\bibfield  {title} {\bibinfo {title} {{Moat regimes within a
  (2+1)-flavor Polyakov-quark-meson model}},\ }\href
  {https://doi.org/10.1103/jjs8-mj6f} {\bibfield  {journal} {\bibinfo
  {journal} {Phys. Rev. D}\ }\textbf {\bibinfo {volume} {112}},\ \bibinfo
  {pages} {034013} (\bibinfo {year} {2025})},\ \Eprint
  {https://arxiv.org/abs/2504.18874} {arXiv:2504.18874 [hep-ph]} \BibitemShut
  {NoStop}%
\bibitem [{\citenamefont {Rennecke}\ and\ \citenamefont
  {Yin}(2026{\natexlab{b}})}]{Rennecke:2026ziy}%
  \BibitemOpen
  \bibfield  {author} {\bibinfo {author} {\bibfnamefont {F.}~\bibnamefont
  {Rennecke}}\ and\ \bibinfo {author} {\bibfnamefont {S.}~\bibnamefont {Yin}},\
  }\bibfield  {title} {\bibinfo {title} {{Dissecting the moat regime at low
  energies II: Correlations}},\ }\href@noop {} {\  (\bibinfo {year}
  {2026}{\natexlab{b}})},\ \Eprint {https://arxiv.org/abs/2609.32563}
  {arXiv:2609.32563 [hep-ph]} \BibitemShut {NoStop}%
\bibitem [{\citenamefont {Han}\ \emph {et~al.}(2026)\citenamefont {Han},
  \citenamefont {Wu}, \citenamefont {Chen}, \citenamefont {Huang},
  \citenamefont {Li},\ and\ \citenamefont {Fu}}]{Han:2025sld}%
  \BibitemOpen
  \bibfield  {author} {\bibinfo {author} {\bibfnamefont {S.-n.}\ \bibnamefont
  {Han}}, \bibinfo {author} {\bibfnamefont {J.}~\bibnamefont {Wu}}, \bibinfo
  {author} {\bibfnamefont {Y.-r.}\ \bibnamefont {Chen}}, \bibinfo {author}
  {\bibfnamefont {Y.-z.}\ \bibnamefont {Huang}}, \bibinfo {author}
  {\bibfnamefont {F.}~\bibnamefont {Li}},\ and\ \bibinfo {author}
  {\bibfnamefont {W.-j.}\ \bibnamefont {Fu}},\ }\bibfield  {title} {\bibinfo
  {title} {{Deuteron yields near the QCD phase transition}},\ }\href
  {https://doi.org/10.1103/242z-g3b5} {\bibfield  {journal} {\bibinfo
  {journal} {Phys. Rev. D}\ }\textbf {\bibinfo {volume} {113}},\ \bibinfo
  {pages} {114032} (\bibinfo {year} {2026})},\ \Eprint
  {https://arxiv.org/abs/2511.21117} {arXiv:2511.21117 [nucl-th]} \BibitemShut
  {NoStop}%
\bibitem [{\citenamefont {Fu}\ \emph {et~al.}(2025{\natexlab{b}})\citenamefont
  {Fu}, \citenamefont {Huang}, \citenamefont {Pawlowski}, \citenamefont {Tan},\
  and\ \citenamefont {Zhou}}]{Fu:2025hcm}%
  \BibitemOpen
  \bibfield  {author} {\bibinfo {author} {\bibfnamefont {W.-j.}\ \bibnamefont
  {Fu}}, \bibinfo {author} {\bibfnamefont {C.}~\bibnamefont {Huang}}, \bibinfo
  {author} {\bibfnamefont {J.~M.}\ \bibnamefont {Pawlowski}}, \bibinfo {author}
  {\bibfnamefont {Y.-y.}\ \bibnamefont {Tan}},\ and\ \bibinfo {author}
  {\bibfnamefont {L.-j.}\ \bibnamefont {Zhou}},\ }\bibfield  {title} {\bibinfo
  {title} {{Four-quark scatterings in QCD III}},\ }\href
  {https://doi.org/10.1103/4sh5-w4yc} {\bibfield  {journal} {\bibinfo
  {journal} {Phys. Rev. D}\ }\textbf {\bibinfo {volume} {112}},\ \bibinfo
  {pages} {054047} (\bibinfo {year} {2025}{\natexlab{b}})},\ \Eprint
  {https://arxiv.org/abs/2502.14388} {arXiv:2502.14388 [hep-ph]} \BibitemShut
  {NoStop}%
\bibitem [{\citenamefont {fQCD collaboration}()}]{fQCD}%
  \BibitemOpen
  \bibfield  {author} {\bibinfo {author} {\bibnamefont {fQCD collaboration}},\
  }\href {https://fqcd-collaboration.github.io} {\bibinfo  {journal}
  {https://fqcd-collaboration.github.io}\ }\BibitemShut {NoStop}%
\end{thebibliography}%

%%%%%%%%%%%%%%%%%%%%%%%%%%%%%%%%%%%%%%%%%%%%%
%\newpage 

\clearpage

%\appendix 
\renewcommand{\thesubsection}{{S.\arabic{subsection}}}
\setcounter{section}{0}
\titleformat*{\section}{\centering \Large \bfseries}

\onecolumngrid

%\begin{widetext}
%	\newcounter{totalequations}
\section*{Supplemental Materials}
%	\parttoc % Insert the appendix TOC

These Supplemental Materials provide further details: the derivation of correlation functions for general operators in \sec{app:Corr-operators}, the relation between baryon number correlations and femtoscopic correlation functions in \sec{app:femtoscopy}, the conserved current and the resulting properties of two-point baryon number correlations in \sec{app:properties-C2B}, and explicit expressions for the flow equations of the 1PI correlation functions in \sec{app:FlowEquation}.

%%%%%%%%%%%%%%%%%%%%%%%%%%%%%%%%%%%%%%%%%%%%%%%%%%%%%%%%%%%%%%%%%%%%%%%%%%%%%%%%%%%%%%%%%%%%%%%%%%%%%%%%%%%%%%%%%%%%%%%
\subsection{Correlation functions of operators}
\label{app:Corr-operators}

We begin with the generating functional 
\begin{align}
    Z[J, \mu_{_O}]&=\int (\mathcal{D} \hat\Phi) \exp\Big\{-S[\hat\Phi]+J^a\hat\Phi_a+ \mu_{_O} O[\hat\Phi] \Big\}\,,\label{eq:Z}
\end{align}
where we have used the shorthand notations:
\begin{align}
    J^a\hat\Phi_a &\equiv \int d^4 x\, J^a(x)\hat\Phi_a(x)\,,\\[2ex]
    \mu_{_O} O&\equiv \int d^4 x \,\mu_{_O}(x) O[\hat\Phi](x)\,.
\end{align}
In \Eq{eq:Z}, $S[\hat\Phi]$ stands for a classical action with the fields $\hat\Phi_a$, where $\hat\Phi$ denotes all fields in the theory, and the subscript $a$ distinguishes different species, components, and internal indices. Summation over $a$ is implied in \Eq{eq:Z}. Note that the operator $O[\hat\Phi]$ is constructed from the elementary fields $\hat\Phi$. For instance, the baryon number density consists of bilinear quark fields. It is convenient to introduce the Schwinger generating functional for the connected correlation functions, i.e.,
\begin{align}
    W[J, \mu_{_O}]&= \ln  Z[J, \mu_{_O}]\,.\label{eq:W}
\end{align}
The expectation value of the fields is then
\begin{align}
    \Phi_a &\equiv \langle \hat\Phi_a \rangle= \frac{\delta W[J, \mu_{_O}]}{\delta J^a}\,,  \label{}
\end{align}
and that of the operator
\begin{align}
    \langle O \rangle= \frac{\delta W[J, \mu_{_O}]}{\delta \mu_{_O}}\,,  \label{eq:O1}
\end{align}
respectively. The two-point correlation functions of the fields, i.e., the propagators, and of the operator are given by
\begin{align}
    G_{ab} &\equiv \langle \hat\Phi_a \hat\Phi_b \rangle_c \equiv \langle \hat\Phi_a \hat\Phi_b \rangle-\langle \hat\Phi_a\rangle\langle \hat\Phi_b\rangle  \nonumber\\[2ex]
  &=\frac{\delta^2 W[J, \mu_{_O}]}{\delta J^a \delta J^b}\,,  \label{eq:Gpropa}
\end{align}
and 
\begin{align}
    \langle O O \rangle_c \equiv \langle O O \rangle-\langle O \rangle\langle O\rangle =\frac{\delta^2 W[J, \mu_{_O}]}{\delta \mu_{_O} \delta \mu_{_O}}\,,  \label{eq:O2}
\end{align}
respectively, where time ordering $\mathcal{T}$, as in \Eq{eq:C2B}, is implicit. If $O$ is the baryon number density, \Cref{eq:O2} is precisely the baryon number correlation function in \Eq{eq:C2B}.

The one-particle-irreducible (1PI) effective action can be obtained from the Schwinger generating functional via the Legendre transformation, viz.,
\begin{align}
    \Gamma[\Phi, \mu_{_O}]=-W[J, \mu_{_O}]+J^a\Phi_a\,.  \label{eq:Gam}
\end{align}
We use the notation
\begin{align}
    J^a\Phi_a&=\gamma^a_{\phantom{a} b} \Phi_a J^b\,,  \label{eq:JPhi}
\end{align}
with 
\begin{align}
    \gamma^a_{\phantom{a} b}&= \begin{cases}
    -\delta^a_{\phantom{a} b}, \quad \text{both $a$ and $b$ are fermionic,} \\
    \delta^a_{\phantom{a} b}, \quad\hspace{0.25cm} \text{otherwise.}
    \end{cases}
\end{align}
Here $\delta^a_{\phantom{a} b}$ is the Kronecker delta. Thus, both the bosonic and fermionic fields are treated on the same footing. One arrives at
\begin{align}
    \frac{\delta \Gamma[\Phi, \mu_{_O}]}{\delta \Phi_a}&=\gamma^a_{\phantom{a} b} J^b\,, \label{eq:dGamdPhi}
\end{align}
which is the equation of motion (EoM) for the expectation value of fields $\Phi$ at a given external source $J$. Differentiating both sides of \Eq{eq:dGamdPhi} with respect to $J$, one obtains
\begin{align}
    \gamma^a_{\phantom{a} b}&=\frac{\delta^2 \Gamma[\Phi, \mu_{_O}]}{\delta J^b \delta \Phi_a}=\frac{\delta \Phi_c}{\delta J^b}\frac{\delta^2 \Gamma[\Phi, \mu_{_O}]}{\delta \Phi_c \delta \Phi_a}\nonumber\\[2ex]
  &=\frac{\delta^2 W[J, \mu_{_O}]}{\delta J^b \delta J^c}\frac{\delta^2 \Gamma[\Phi, \mu_{_O}]}{\delta \Phi_c \delta \Phi_a}\,. \label{}
\end{align}
Thus, one has
\begin{align}
    G_{ab}&=\gamma^c_{\phantom{a}a}\Big(\Gamma^{(2)}[\Phi, \mu_{_O}]\Big)^{-1}_{cb}\,,  \label{eq:invgam2}
\end{align}
with
\begin{align}
  \Big(\Gamma^{(2)}[\Phi, \mu_{_O}]\Big)^{ab}&\equiv \frac{\delta^2\Gamma[\Phi, \mu_{_O}]}{\delta \Phi_a \delta \Phi_b}\,.  \label{eq:d2GadPhi2}
\end{align}

We now set the source for the fields to $J=0$ and denote the corresponding fields by $\bar \Phi$. From the EoM in \Eq{eq:dGamdPhi}, one obtains 
\begin{align}
    \frac{\delta \Gamma[\Phi, \mu_{_O}]}{\delta \Phi_a}\bigg\vert_{\Phi=\bar \Phi(\mu_{_O})}=0\,, \label{eq:EoS-Phi}
\end{align}
which in turn determines the dependence of $\bar \Phi$ on $\mu_{_O}$, i.e., $\bar \Phi(\mu_{_O})$. At $J=0$, from \Eq{eq:Gam} one has
\begin{align}
    W[J=0, \mu_{_O}]=-\Gamma[\bar \Phi(\mu_{_O}), \mu_{_O}]\,,  \label{eq:W-J0}
\end{align}
which indicates clearly that the effective action depends on $\mu_{_O}$ not only explicitly, but also implicitly through the fields. Substituting \Eq{eq:W-J0} into \Eq{eq:O1} and \Eq{eq:O2}, one finds the expectation value of the operator
\begin{align}
    \langle O \rangle &= \frac{\delta W[J=0, \mu_{_O}]}{\delta \mu_{_O}}=-\frac{\delta \Gamma[\bar \Phi(\mu_{_O}), \mu_{_O}]}{\delta \mu_{_O}}\nonumber\\[2ex]
    &=-\frac{\delta \Gamma[\Phi, \mu_{_O}]}{\delta \mu_{_O}}\bigg\vert_{\Phi=\bar \Phi(\mu_{_O})} -\frac{\delta \bar \Phi_a(\mu_{_O})}{\delta \mu_{_O}}\frac{\delta \Gamma[\Phi, \mu_{_O}]}{\delta \Phi_a}\bigg\vert_{\Phi=\bar \Phi(\mu_{_O})}\nonumber\\[2ex]
    &=-\frac{\delta \Gamma[\Phi, \mu_{_O}]}{\delta \mu_{_O}}\bigg\vert_{\Phi=\bar \Phi(\mu_{_O})}\nonumber\\[2ex]
    &\equiv -\frac{\delta \Gamma }{\delta \mu_{_O}}\,,  \label{}
\end{align}
where we have used \Eq{eq:EoS-Phi}. For the two-point correlation function of the operator, one obtains
\begin{align}
    \langle O O \rangle_c &=\frac{\delta^2 W[J=0, \mu_{_O}]}{\delta \mu_{_O} \delta \mu_{_O}}=-\frac{\delta^2 \Gamma[\bar \Phi(\mu_{_O}), \mu_{_O}]}{\delta \mu_{_O} \delta \mu_{_O}}\nonumber\\[2ex]
    &=-\frac{\delta}{\delta \mu_{_O}}\bigg(\frac{\delta \Gamma[\Phi, \mu_{_O}]}{\delta \mu_{_O}}\bigg\vert_{\Phi=\bar \Phi(\mu_{_O})}\bigg)\nonumber\\[2ex]
    &=-\frac{\delta^2 \Gamma[\Phi, \mu_{_O}]}{\delta \mu_{_O} \delta \mu_{_O}}\bigg\vert_{\Phi=\bar \Phi(\mu_{_O})} -\frac{\delta \bar \Phi_a(\mu_{_O})}{\delta \mu_{_O}}\frac{\delta^2 \Gamma[\Phi, \mu_{_O}]}{\delta \Phi_a \delta \mu_{_O}}\bigg\vert_{\Phi=\bar \Phi(\mu_{_O})}\,.  \label{eq:O2-b}
\end{align}
From the EoM in \Eq{eq:EoS-Phi}, one readily finds
\begin{align}
    \frac{\delta }{\delta \mu_{_O}}\bigg(\frac{\delta \Gamma[\Phi, \mu_{_O}]}{\delta \Phi_a}\bigg\vert_{\Phi=\bar \Phi(\mu_{_O})}\bigg)=0\,, 
\end{align}
that is
\begin{align}
    &\quad \frac{\delta \bar \Phi_b(\mu_{_O})}{\delta \mu_{_O}}\frac{\delta^2 \Gamma[\Phi, \mu_{_O}]}{\delta \Phi_b \delta \Phi_a}\bigg\vert_{\Phi=\bar \Phi(\mu_{_O})}+\frac{\delta^2 \Gamma[\Phi, \mu_{_O}]}{\delta \mu_{_O} \delta \Phi_a}\bigg\vert_{\Phi=\bar \Phi(\mu_{_O})}=0\,.
\end{align}
Solving this equation gives
\begin{align}
    \frac{\delta \bar \Phi_b(\mu_{_O})}{\delta \mu_{_O}}=-\frac{\delta^2 \Gamma[\Phi, \mu_{_O}]}{\delta \mu_{_O} \delta \Phi_a}\bigg\vert_{\Phi=\bar \Phi(\mu_{_O})}\bigg(\frac{\delta^2 \Gamma[\Phi, \mu_{_O}]}{\delta \Phi \delta \Phi}\bigg\vert_{\Phi=\bar \Phi(\mu_{_O})}\bigg)^{-1}_{ab}\,.\label{eq:dPhidmu}
\end{align}
Inserting \Eq{eq:dPhidmu} into \Eq{eq:O2-b}, one obtains
\begin{align}
    \langle O O \rangle_c &=-\frac{\delta^2 \Gamma[\bar \Phi, \mu_{_O}]}{\delta \mu_{_O} \delta \mu_{_O}} +\frac{\delta^2 \Gamma[\bar\Phi, \mu_{_O}]}{\delta \mu_{_O} \delta \bar \Phi_a}\bigg(\frac{\delta^2 \Gamma[\bar \Phi, \mu_{_O}]}{\delta \bar \Phi \delta \bar \Phi}\bigg)^{-1}_{ab}\frac{\delta^2 \Gamma[\bar \Phi, \mu_{_O}]}{\delta \bar\Phi_b \delta \mu_{_O}}\,.  \label{eq:O2-c}
\end{align}
Note that the first term on the right-hand side denotes the 1PI vertex, and the second term consists of two 1PI vertices connected by a propagator, as shown in panel (a) of \Fig{fig:C2-diagram}.

%%%%%%%%%%%%%%%%%%%%%%%%%%%%%%%%%%%%%%%%%%%%%%%%%%%%%%%%%%%%%%%%%%%%%%%%%%%%%%%%%%%%%%%%%%%%%%%%%%%%%%%%%%%%%%%%%%%%%%%
\subsection{Relation between baryon number correlations and femtoscopic correlation functions}
\label{app:femtoscopy}

In this section we relate the two-point baryon number correlations discussed in the main text to the two-particle correlation functions measured in femtoscopy. Let $P_1(p)$ denote the single-particle momentum distribution averaged over the selected collision events and $P_2(p_1,p_2)$ the two-particle distribution in the same event sample. The femtoscopic correlation function is defined as
\begin{align}
    C_{\mathrm{fem}}(p_1,p_2)=\frac{P_2(p_1,p_2)}{P_1(p_1)P_1(p_2)}\,,\label{eq:Craw-def}
\end{align}
which can also be represented in terms of emission-source functions, i.e.,
\begin{align}
    C_{\mathrm{fem}}(p_1,p_2)=\frac{1}{N_1(p_1)N_1(p_2)} \int d^4x_1\,d^4x_2\,\avg{S_e(x_1,p_1)S_e(x_2,p_2)}_e\,\mathcal{K}_{12}\,,\label{eq:Craw-source}
\end{align}
with
\begin{align}
    N_1(p_i)=\int d^4x_i\,\bar S(x_i,p_i)\,,\qquad \bar S(x,p)=\avg{S_e(x,p)}_e\,.\label{eq:Ni-Sbar}
\end{align}
Here $S_e(x,p)$ is the single-particle emission function of the $e$-th event, and $\avg{\cdots}_e$ denotes the event average. The two-body kernel $\mathcal{K}_{12}$ encodes quantum statistics and final-state interactions and is commonly written as
\begin{align}
    \mathcal{K}_{12}=\sum_S w_S\left|\Psi^{(-)}_{\bm{k}^*,S}(\bm{r}^*)\right|^2\,,\label{eq:K12}
\end{align}
where $\bm{k}^*$ and $\bm{r}^*$ denote the relative momentum and the relative emission position in the pair rest frame, respectively. $\Psi^{(-)}$ stands for the antisymmetrized wave function of a pair of identical fermions; $S$ is the total spin and $w_S$ is its weight. In experiments $\bm{q}=2\bm{k}^*$ is also commonly used. Note that \Eq{eq:Craw-source} relies on the following assumptions: (i) particles are emitted approximately independently once the source is given; (ii) quantum statistics and final-state interactions of the pair can be described by two-body wave functions; (iii) the emission function varies sufficiently smoothly over the relevant momentum range; and (iv) the time difference can be dealt with through the relative distance in the pair rest frame.

Assume that the baryon density in the source fluctuates from event to event and that these fluctuations affect the emission rate. Expanding the emission function to linear order in density fluctuations gives
\begin{align}
    S_e(x_i,p_i)\simeq \bar S_i+A_i\,\delta n_{B,e}(x_i)\,,\qquad A_i=\frac{\partial S(x_i,p_i)}{\partial n_B}\bigg \vert_{n_B=\avg{n_B}}\,,\label{eq:Se-linear}
\end{align}
with $\bar S_i\equiv\bar S(x_i,p_i)$. Here $\delta n_{B,e}$ denotes the density fluctuation inside the emission region of the $e$-th event. The baryon number density correlation defined in the main text is precisely
\begin{align}
    C_2^B(x_1,x_2)=\avg{\delta n_{B,e}(x_1)\,\delta n_{B,e}(x_2)}_e\,.\label{eq:GB-src}
\end{align}
Hence, one obtains
\begin{align}
    \avg{S_e(x_1,p_1)S_e(x_2,p_2)}_e & \simeq \bar S_1\bar S_2+A_1A_2\,C_2^B(x_1,x_2)\nonumber\\[2ex]
    &=\bar S_1\bar S_2\Big[1+\alpha_1 \alpha_2\,C_2^B(x_1,x_2)\Big]\,,\label{eq:SeSe}
\end{align}
where we have used $\avg{\delta n_{B,e}}_e=0$ and introduced the relative response coefficients
\begin{align}
    \alpha_i(x_i,p_i)=\frac{A_i}{\bar S_i}\,.\label{eq:alpha-def}
\end{align}
Substituting this into \Eq{eq:Craw-source} then gives
\begin{align}
    C_{\mathrm{fem}}(p_1,p_2)=\frac{1}{N_1(p_1)N_1(p_2)}\int d^4x_1\,d^4x_2\,\bar S_1\bar S_2\Big[1+\alpha_1 \alpha_2\,C_2^B(x_1,x_2)\Big] \mathcal{K}_{12}\,.\label{eq:Craw-fluct}
\end{align}

To simplify \Eq{eq:Craw-fluct}, we assume that both particles are emitted at the same time $t_f$ and that the emission function in \Eq{eq:Ni-Sbar} takes the form
\begin{align}
    \bar S(x_i,p_i)=N_1(p_i)\,P_i(\bm{x}_i|p_i)\,\delta(t_i-t_f)\,,
\end{align}
where the spatial emission distribution is normalized as
\begin{align}
    \int d^3\bm{x}_i\,P_i(\bm{x}_i|p_i)=1\,. \label{eq:int-P-1}
\end{align}
\Cref{eq:Craw-fluct} then reduces to
\begin{align}
    C_{\mathrm{fem}}(\bm{q})=\int d^3\bm{x}_1\,d^3\bm{x}_2\,P_1(\bm{x}_1)P_2(\bm{x}_2)\Big[1+\alpha_1\alpha_2\,C_2^B(\tau=0, \bm{r}=\bm{x}_1-\bm{x}_2)\Big]\mathcal{K}_{\bm{q}}(\bm{x}_1,\bm{x}_2)\,.\label{eq:Craw-q}
\end{align}
Here $\bm{q}=\bm{p}_1-\bm{p}_2$, and $C_2^B$ denotes the equal-time correlation function; $\tau=0$ is suppressed in what follows. If, in addition, the kernel depends only on the relative position and the response coefficients are constant over the integration region, $\alpha_1=\alpha_2\equiv\alpha$, changing variables to $\bm{r}=\bm{x}_1-\bm{x}_2$ and $\bm{X}=(\bm{x}_1+\bm{x}_2)/2$, one arrives at
\begin{align}
    C_{\mathrm{fem}}(\bm{q})=\int d^3\bm{r}\,S_0(\bm{r})\left[1+\alpha^2\,C_2^B(\bm{r})\right]\mathcal{K}_{\bm{q}}(\bm{r})\,,\label{eq:Craw-r}
\end{align}
where
\begin{align}
    S_0(\bm{r})\equiv\int d^3\bm{X}\,P_1\!\left(\bm{X}+\frac{\bm{r}}{2}\right)P_2\!\left(\bm{X}-\frac{\bm{r}}{2}\right)\,,
\end{align}
is the probability density for two particles to have the relative emission position $\bm{r}$. It then follows that
\begin{align}
    \int d^3\bm{r}\,S_0(\bm{r})=1\,,
\end{align}
from the normalization condition in \Eq{eq:int-P-1}. In \Eq{eq:Craw-r}, the correction in square brackets describes how density fluctuations modify the probability of finding a pair with relative emission position $\bm{r}$. If final-state interactions are neglected and only quantum statistics of identical particles is retained, the wave-function kernel for two identical fermions reads
\begin{align}
    \mathcal{K}_{\bm{q}}(\bm{r})=1-\frac{1}{2}\cos(\bm{q}\cdot\bm{r})\,.
\end{align}

%%%%%%%%%%%%%%%%%%%%%%%%%%%%%%%%%%%%%%%%%%%%%%%%%%%%%%%%%%%%%%%%%%%%%%%%%%%%%%%%%%%%%%%%%%%%%%%%%%%%%%%%%%%%%%%%%%%%%%%
\subsection{Conserved current and properties of two-point baryon number correlations}
\label{app:properties-C2B}

The second-order baryon number cumulant in \Eq{eq:deltaNB2} reads
\begin{align}
    \langle(\delta N_B)^2 \rangle &=\Big \langle \mathcal{T}\Big(\delta N_B(\tau_1)\delta N_B(\tau_2)\Big) \Big\rangle \bigg\vert_{\tau_1=\tau_2}\nonumber\\[2ex]
    &=\int d^3\bm{x}_1 \int d^3\bm{x}_2\Big \langle \mathcal{T}\Big(\delta n_B(\tau_1, \bm{x}_1)\delta n_B(\tau_2, \bm{x}_2)\Big) \Big\rangle \bigg\vert_{\tau_1=\tau_2}\nonumber\\[2ex]
    &=\int d^3\bm{x}_1 \int d^3\bm{x}_2 \,C_2^B(\tau=0,\bm{x}_1-\bm{x}_2)\,.
\end{align}
Changing the integral variable $\bm{x}_1$ to $\bm{x}=\bm{x}_1-\bm{x}_2$, one arrives at
\begin{align}
    \langle(\delta N_B)^2 \rangle&= \int d^3\bm{x}_2 \int d^3\bm{x} \,C_2^B(\tau=0,\bm{x})\nonumber\\[2ex]
    &= V \int d^3\bm{x} \,C_2^B(\tau=0,\bm{x})\nonumber\\[2ex]
    &=V C_2^B(\tau=0,\bm{p}=0)\,. \label{eq:deltaNB2-C2B}
\end{align}

Since the baryon number current $j^B_\mu$ is conserved, i.e.,
\begin{align}
    \partial_\mu j^B_\mu=0\,, \quad  j^B_\mu= \frac{1}{3} \,\bar q \gamma_\mu q\,,
\end{align}
one finds
\begin{align}
    \partial_\tau N_B(\tau)=\int d^3\bm{x}\, \partial_\tau n_B(\tau,\bm{x})=0 \,.
\end{align}
Consequently, one has
\begin{align}
    &\quad\partial_\tau \int d^3\bm{x} \, C_2^B(\tau,\bm{x})\nonumber\\[2ex]
    &= \partial_\tau \int d^3\bm{x} \Big \langle \mathcal{T} \Big(\delta n_B(\tau,\bm{x}) \,\delta n_B(0,0)\Big)\Big \rangle\nonumber\\[2ex]
    &=0 \,,
\end{align}
which yields
\begin{align}
    \partial_\tau C_2^B(\tau,\bm{p}=0)=0 \,,
\end{align}
that is
\begin{align}
    C_2^B(\tau,\bm{p}=0)=C_2^B(\tau=0,\bm{p}=0) \,.
\end{align}
Therefore, one has
\begin{align}
    C_2^B(p_0=0,\bm{p}=0)& = \int_{0}^{1/T} d{\tau} C_2^B(\tau,\bm{p}=0)\nonumber\\[2ex]
    &=\frac{1}{T}C_2^B(\tau=0,\bm{p}=0) \nonumber\\[2ex]
    &=\sum_{n=-\infty}^{\infty} C_2^B(p_0,\bm{p}=0)\,,
\end{align}
which is the constraint on the two-point baryon number correlation implied by conservation of the baryon number current.

%%%%%%%%%%%%%%%%%%%%%%%%%%%%%%%%%%%%%%%%%%%%%%%%%%%%%%%%%%%%%%%%%%%%%%%%%%%%%%%%%%%%%%%%%%%%%%%%%%%%%%%%%%%%%%%%%%%%%%%
\subsection{Flow equations of 1PI correlation functions}
\label{app:FlowEquation}

In this section we present the flow equations of 1PI correlation functions $\Gamma^{(2)}_{k,\mu_B \mu_B} \equiv \delta^2 \Gamma_k/(\delta \mu_B \delta \mu_B)$ and $\Gamma^{(2)}_{k,\mu_B \sigma} \equiv \delta^2 \Gamma_k/(\delta \mu_B \delta \sigma)$, where the dependence on the renormalization group (RG) scale $k$ is made explicit. The flow equations read
\begin{align}
    \partial_t \Gamma_{k,\mu_B\mu_B}^{(2)}(p_0,|\bm{p}|)&= 4N_f N_c k^{2}\sum_{i=1}^{2}\int_{D_i}\mathrm d\tilde\mu\;\mathcal B_i \,,\label{eq:flow-mumu} \\[2ex]
    \partial_t \Gamma_{k,\mu_B\sigma}^{(2)}(p_0,|\bm{p}|)&= 4N_f N_c k^{2} \bar{h}_k \bar{m}_{q,k}\sqrt{Z_{\phi,k}}\left(\int_{D_1}\mathrm d\tilde\mu\,\tilde\ell_{11}^{(2,1)}+\int_{D_2}\mathrm d\tilde\mu\,\tilde\ell_{12}^{(2,1)}\right)\,.\label{eq:flow-musigma}
\end{align}
Here, $t=\ln(k/\Lambda)$ denotes the RG time and $\Lambda$ is a reference scale. $N_c=3$ is the number of colors, and we take $N_f=2$ for the $u$ and $d$ light quarks. $\bar{h}_k$ and $\bar{m}_{q,k}$ stand for the renormalized Yukawa coupling and quark mass, respectively. $Z_{\phi,k}$ is the wave function for the scalar--pseudoscalar mesons; see, e.g., \cite{Fu:2019hdw, Fu:2024rto,  Wang:2026xwa} for details. The functions $\mathcal B_i$ appearing in the integrands of \Eq{eq:flow-mumu} are defined by
\begin{align}
    \mathcal B_1&= \ell_{11}^{(2,0)}+(1+F_1)\,\ell_{11}^{(1,1)}-\big(2E_1^{2}+2\bar{m}_{q,k}^{2}+p_0^{2}+2k^{2}F_1\big)\ell_{11}^{(2,1)}\,,\label{eq:B1} \\[2ex]
    \mathcal B_2&= \ell_{12}^{(2,0)}+(1+F_2)\,\ell_{12}^{(1,1)}-\Big[\big(E_1^{2}+E_2^{2}+2\bar{m}_{q,k}^{2}+p_0^{2}\big)
  +2k^{2}F_2\Big]\ell_{12}^{(2,1)}\,,\label{eq:B2}
\end{align}
with
\begin{align}
    E_1&\equiv\sqrt{k^2+\bar{m}_{q,k}^2}\,, \qquad E_2\equiv\sqrt{(\bm{p}+\bm{q})^2+\bar{m}_{q,k}^2}\,,
\end{align}
and
\begin{align}
    F_1&\equiv \frac{(\bm{p}+\bm{q})\cdot\bm{q}}{|\bm{p}+\bm{q}|\,|\bm{q}|}\,, \qquad F_2 \equiv \frac{(\bm{p}+\bm{q})\cdot\bm{q}}{|\bm{q}|\,k}\,.
\end{align}
The integration measure in \Eqs{eq:flow-mumu,eq:flow-musigma} reads
\begin{align}
    \mathrm d\tilde\mu \equiv \frac{d^{3}\bm{q}}{(2\pi)^{3}}\left(1-\eta_{q,k}\left(1-\frac{|\bm{q}|}{k}\right)\right)\,,
\end{align}
where $\eta_{q,k}$ denotes the quark anomalous dimension. The integration domains in \Eqs{eq:flow-mumu,eq:flow-musigma} are determined by the relative size of $(\bm{p}+\bm{q})^2$ and $k^2$, that is
\begin{align}
    D_1&:\quad \theta\bigl(k^{2}-(\bm{p}+\bm{q})^{2}\bigr) \theta\bigl(k^{2}-\bm{q}^{2}\bigr)\,,\\[2ex]
    D_2&:\quad \theta\bigl(-k^{2}+(\bm{p}+\bm{q})^{2}\bigr) \theta\bigl(k^{2}-\bm{q}^{2}\bigr)\,.
\end{align}

The flow equations in \Eqs{eq:flow-mumu,eq:flow-musigma,eq:B1,eq:B2} are expressed in terms of threshold functions, which are defined through Matsubara sums as
\begin{align}
    \ell^{(i,j)}_{ab} &\equiv T\sum_{n\in\mathbb{Z}}\frac{1}{\bigl((q_0+i\mu)^2+E_a^2\bigr)^i\bigl((q_0+p_0+i\mu)^2+E_b^2\bigr)^j}+(p_0\to -p_0)\,,\\[2ex]
    \tilde\ell^{(i,j)}_{ab} &\equiv T\sum_{n\in\mathbb{Z}} \frac{-i(q_0+i\mu)-i(q_0+p_0+i\mu)}{\bigl((q_0+i\mu)^2+E_a^2\bigr)^i \bigl((q_0+p_0+i\mu)^2+E_b^2\bigr)^j}+(p_0\to -p_0)\,,
\end{align}
with the Matsubara frequency $q_0=(2n+1)\pi T$ and $a,b\in\{1,2\}$. Carrying out the Matsubara sums analytically gives
\begin{align}
    \ell^{(2,0)}_{12}&=\frac{1}{2E_1^{3}}\bigl(1-n_F(E_1+\mu)-n_F(E_1-\mu)\bigr)+\frac{1}{2E_1^{2}}\bigl(n_F'(E_1+\mu)+n_F'(E_1-\mu)\bigr)\,, \label{eq:ell20} \\[2ex]
    \ell^{(1,1)}_{12}&=\frac{1-n_F(E_1+\mu)-n_F(E_1-\mu)}{2E_1}\left[\frac{1}{E_2^2-(E_1-ip_0)^2}+\frac{1}{E_2^2-(E_1+ip_0)^2}\right] \nonumber\\[2ex]
    &\quad+\frac{1-n_F(E_2+\mu)-n_F(E_2-\mu)}{2E_2}\left[\frac{1}{E_1^2-(E_2+ip_0)^2}+\frac{1}{E_1^2-(E_2-ip_0)^2}\right]\,,\label{eq:ell11pq} \\[2ex]
    \ell^{(2,1)}_{12}&=\frac{1-n_F(E_2+\mu)-n_F(E_2-\mu)}{2E_2}\left[\frac{1}{\bigl(E_1^2-(E_2-ip_0)^2\bigr)^2}+\frac{1}{\bigl(E_1^2-(E_2+ip_0)^2\bigr)^2}\right] \nonumber\\[2ex]
    &\quad+\frac{1-n_F(E_1+\mu)-n_F(E_1-\mu)}{4E_1^3}\left[\frac{E_2^2-3E_1^2-4iE_1p_0+p_0^2}{\bigl(E_2^2-(E_1+ip_0)^2\bigr)^2}+\frac{E_2^2-3E_1^2+4iE_1p_0+p_0^2}{\bigl(E_2^2-(E_1-ip_0)^2\bigr)^2}\right] \nonumber\\[2ex]
    &\quad+\frac{n_F'(E_1+\mu)+n_F'(E_1-\mu)}{4E_1^2}\left[\frac{1}{E_2^2-(E_1+ip_0)^2}+\frac{1}{E_2^2-(E_1-ip_0)^2}\right]\,, \\[2ex]
    \tilde\ell^{(2,1)}_{12}&=\frac{2\bigl[n_F(E_1-\mu)-n_F(E_1+\mu)+n_F(E_2-\mu)-n_F(E_2+\mu)\bigr]\bigl[(E_1^2-E_2^2)^2-4E_2^2p_0^2-p_0^4\bigr]}{(E_1+E_2-ip_0)^2(E_1-E_2+ip_0)^2(E_1-E_2-ip_0)^2(E_1+E_2+ip_0)^2}\nonumber\\[2ex]
    &\quad -\frac{\bigl[n_F'(E_1-\mu)-n_F'(E_1+\mu)\bigr](E_1^2-E_2^2)}{E_1(E_1-E_2-ip_0)(E_1+E_2-ip_0)(E_1-E_2+ip_0)(E_1+E_2+ip_0)}\,.
\end{align}
The fermionic distribution functions are given by
\begin{align}
    n_F(x)=\begin{cases} \displaystyle \frac{1+2\bar{L}\,e^{x/T}+L\,e^{2x/T}} {1+3\bar{L}\,e^{x/T}+3L\,e^{2x/T}+e^{3x/T}},\quad x=E-\mu\,,\\[2ex]
    \displaystyle \frac{1+2L\,e^{x/T}+\bar{L}\,e^{2x/T}}{1+3L\,e^{x/T}+3\bar{L}\,e^{2x/T}+e^{3x/T}}, \quad x=E+\mu \,,\end{cases}
\end{align}
where $L$ and $\bar{L}$ denote the Polyakov loop and its conjugate, respectively. $n_F'(x)$ denotes its derivative.

\end{document}